\documentclass[11pt]{article}
\usepackage[T1]{fontenc}
\usepackage{lmodern}
\usepackage[letterpaper,margin=1in]{geometry}
\usepackage{amsmath,amssymb,amsthm,mathtools}
\usepackage{booktabs,array,multirow,enumitem,microtype}
\usepackage{algorithm,algpseudocode}
\usepackage{caption,needspace}
\algrenewcommand\alglinenumber[1]{\scriptsize #1:}
\usepackage[dvipsnames]{xcolor}
\usepackage[colorlinks=true,linkcolor=MidnightBlue,citecolor=MidnightBlue,urlcolor=MidnightBlue,
  bookmarksnumbered=true,pdftitle={Online Fair Division with Unreliable Predictions},
  pdfauthor={Tianqi Chen}]{hyperref}
\usepackage{bookmark}
\setlist{topsep=.45em,itemsep=.2em,parsep=0pt}
\allowdisplaybreaks[1]
\newtheorem{theorem}{Theorem}[section]
\newtheorem{lemma}[theorem]{Lemma}
\newtheorem{proposition}[theorem]{Proposition}
\newtheorem{corollary}[theorem]{Corollary}
\newtheorem{claim}{Claim}
\title{Online Fair Division with Unreliable Predictions}
\author{Tianqi Chen\thanks{School of Mathematical Sciences, Zhejiang University, Hangzhou 310027, P.~R.~China.
  Email: \href{mailto:ctq@zju.edu.cn}{\texttt{ctq@zju.edu.cn}}}}
\date{}
\begin{document}
\maketitle
\begin{abstract}
We study deterministic online fair division among $n\ge2$ agents with nonnegative additive
valuations, where $m$ indivisible goods arrive in arbitrary order and are assigned irrevocably as
their values are revealed. The algorithm receives predictions of each agent's total value or her
value for each good, with two-sided multiplicative error at most $E$ for some unknown $E\ge1$. For
proportionality up to one good (PROP1) with predicted totals and fixed $n$, we simultaneously
achieve optimal smoothness $\Theta(1/\ln\ln E)$ and robustness $\Theta(1/\ln m)$ at any fixed
consistency level $0<c<1$, but exact consistency rules out both rates. With item-value
predictions, we design a $1/3$-consistent algorithm for the maximin share (MMS) that achieves
optimal smoothness $\Theta(1/E)$ for fixed $n$. For envy-freeness up to any good (EFX), the
optimal smoothness is $\Theta(1/E^2)$.
\end{abstract}

\section{Introduction}\label{sec:intro}

Dating back to the pioneering work of Steinhaus~\cite{steinhaus48}, fair division studies how to allocate
scarce resources fairly among agents with different preferences~\cite{bramsTaylor96,moulin03}.
The allocation of indivisible goods arises in a wide range of applications, including distributing
food donations among charities, allocating advertising opportunities to advertisers, and assigning
computing resources to users. In many of these applications, allocation decisions must be made
sequentially. A food bank, for instance, may need to distribute perishable donations immediately
upon arrival, with little knowledge of future donations~\cite{aleksandrov15,procaccia24}.

These applications motivate the study of \emph{online fair division}. A sequence of $m$
indivisible goods arrives in an arbitrary order and must be allocated among $n$ agents. Upon the
arrival of each good, the algorithm observes its value to every agent and must immediately and
irrevocably assign it to one of them. The goal is to ensure that the final allocation is fair.
Classical fairness notions assess whether each agent receives an adequate share of the available
goods or how she values her own bundle relative to those of other agents. Achieving these
guarantees online is particularly challenging because future arrivals can substantially change
what constitutes a fair allocation. Without information about future goods, even a constant
approximation to several classical fairness notions is impossible for deterministic online
algorithms~\cite{ntg}.

In practice, historical data and predictive models can provide useful information about future
arrivals. Recent work has shown that even limited advance information can substantially improve
online fairness guarantees. For example, knowing each agent's total value for all goods suffices
to achieve proportionality up to one good (PROP1)~\cite{npt}. This requires each agent to receive
at least a $1/n$ fraction of her total value after adding at most one good from outside her
bundle. However, predictions derived from historical data are subject to error, and reliable
bounds on their accuracy may be unavailable. This motivates a learning-augmented approach to
online fair division, following the growing literature on online algorithms with
predictions~\cite{lykouris18,purohit18}. We ask the following question.

\begin{quote}
\textbf{How much fairness can an online algorithm guarantee when it has access to predictions of
unknown accuracy?}
\end{quote}

We focus on two prediction models that differ in the amount of information available to the
algorithm. Consider again a food bank distributing donations among local charities. Historical
donation records may allow the food bank to estimate the total value of the donations to each
charity over a given period, even when the number of donations is unknown. We call these
\emph{total-value predictions}. When donors register their donations in advance, the food bank may
also estimate the value of each donation to each charity, with its actual condition revealed upon
arrival. We call these \emph{item-value predictions}. In this model, the algorithm knows the set
of goods but does not know their arrival order. In both models, the prediction error is at most
$E\ge1$ if every prediction $\widehat x$ and its corresponding actual value $x$ satisfy $\widehat
x/E\le x\le E\widehat x$. The algorithm does not know $E$.

Following the standard terminology of learning-augmented algorithms~\cite{bamas20,antoniadis23},
we evaluate an algorithm along three dimensions. \textbf{Consistency} measures the fairness
guarantee when all predictions are accurate. \textbf{Smoothness} describes how this guarantee
deteriorates as the prediction error increases. \textbf{Robustness} measures the guarantee under
arbitrary predictions, which may depend on the number of agents and goods. We are interested in
the guarantees that a single algorithm can achieve simultaneously and the trade-offs among them.

For total-value predictions, the existence of an exact PROP1 algorithm with accurate information
raises a natural question. Can an algorithm achieve nearly exact PROP1 when predictions are
accurate while retaining strong smoothness and robustness guarantees? How does requiring exact
consistency affect these guarantees?

For stronger fairness requirements, more detailed predictions may be necessary. Even exact total
values are insufficient to guarantee any positive approximation to the maximin share (MMS) when
$n\ge3$~\cite{zbw}. With item-value predictions, a natural approach is to compute an allocation
on the predicted instance and follow it as the goods arrive. However, an agent's allocated bundle
may be worth only $1/E$ of its predicted value, while her actual fair share may be $E$ times as
high as predicted. Together, these two effects can lead to a quadratic loss in the approximation
factor. Can an online algorithm improve upon this dependence by exploiting the actual values
revealed on arrival? Does the answer depend on the fairness criterion?

\subsection{Our results}\label{sec:results}

We study the interplay between consistency, smoothness, and robustness for several classical
fairness notions under our two main prediction models. All our algorithms are deterministic and require no
prior knowledge of the prediction error. Table~\ref{tab:main-results} summarizes our main results
for fixed $n$, with smoothness and robustness stated asymptotically in $E$ and $m$, respectively.

\begin{table}[htbp]
\centering
\small
\caption{Summary of our main results.}
\label{tab:main-results}
\renewcommand{\arraystretch}{1.3}
\begin{tabular}{@{}llccc@{}}
\toprule
\textbf{Predictions} &
\textbf{Fairness notion} &
\textbf{Consistency} &
\textbf{Smoothness} &
\textbf{Robustness} \\
\midrule
\multirow{2}{*}{Total-value}
& \multirow{2}{*}{PROP1}
& $0<c<1$
& $\Theta(1/\ln\ln E)$
& $\Theta(1/\ln m)$ \\
&
& $c=1$
& $O(1/(\ln E)^{1/(n+1)})$
& $O(1/m^{1/(n+1)})$ \\
\midrule
\multirow{3}{*}{Item-value}
& TPS and MMS
& $\ge 1/3$
& $\Theta(1/E)$
& $0$ \\
& EF1, $n=2$
& $\ge 1/2$
& $\Theta(1/E)$
& $0$ \\
& EFX
& $\ge 1/\sqrt{2}$
& $\Theta(1/E^2)$
& $0$ \\
\bottomrule
\end{tabular}
\end{table}

\medskip\noindent
\textbf{PROP1 with total-value predictions.} In Section~\ref{sec:prop}, we establish a separation
between exact and approximate consistency for PROP1. For every fixed $n$ and every fixed
consistency requirement $0<c<1$, we design an algorithm that simultaneously achieves optimal
smoothness $\Theta(1/\ln\ln E)$ and robustness $\Theta(1/\ln m)$
(Theorems~\ref{prop:upper} and~\ref{prop:matching}). The algorithm does not require advance
knowledge of the number of goods. Requiring exact consistency rules out both rates
(Theorem~\ref{prop:exact-lower}).

By summing each agent's predicted values over all goods, we can also apply our algorithm to
item-value predictions. For fixed $n$ and any fixed $0<c<1$, this yields a $c$-consistent
algorithm with $\Omega(1/\ln\ln E)$-smoothness and $\Omega(1/\ln m)$-robustness.

\medskip\noindent
\textbf{Share guarantees with item-value predictions.} In Section~\ref{sec:mms}, we show that an
online algorithm can overcome the quadratic dependence on prediction error for MMS. In fact, we
establish our algorithmic guarantees for a stronger benchmark, the truncated proportional share
(TPS), which is at least the MMS for every agent. We design a $1/3$-consistent algorithm for TPS
that achieves $\Omega(1/E)$-smoothness for fixed $n$ (Theorem~\ref{mms:adaptive}). Both guarantees
carry over to MMS (Corollary~\ref{envy:ef1-cor}). We establish a matching smoothness upper bound
of $O(1/E)$ for MMS, proving the optimal dependence on prediction error for both shares
(Theorem~\ref{mms:inverse}).

We further investigate whether our guarantees extend to \emph{frequency predictions}, where each
agent provides only a multiset of predicted values in advance. If the predicted value of each
good is revealed together with its actual value upon arrival, our algorithm makes exactly the
same assignments as with item-value predictions and retains all its guarantees when prediction
error is measured on the revealed pairs.
If only the actual values are revealed upon arrival, we measure prediction error ex post by
comparing each agent's sorted predicted and actual values rank by rank. In this case, every
deterministic online algorithm without prior knowledge of the error bound has a worst-case
approximation factor of $o(1/E)$ for both TPS and MMS (Proposition~\ref{mms:frequency}).

\medskip\noindent
\textbf{EF1 and EFX with item-value predictions.} Our TPS guarantee also yields an algorithm for
envy-freeness up to one good (EF1) for two agents. The same allocation achieves $1/2$-consistency
and $\Omega(1/E)$-smoothness for EF1 (Corollary~\ref{envy:ef1-cor}). We establish a matching
smoothness upper bound of $O(1/E)$, which extends to every fixed $n$ (Theorem~\ref{mms:inverse}).
For envy-freeness up to any good (EFX), we establish an optimal smoothness guarantee of
$\Theta(1/E^2)$ (Proposition~\ref{base:transfer} and Theorem~\ref{envy:efx}).

\subsection{Additional Related Work}\label{sec:related}

\medskip\noindent
\textbf{Learning-augmented algorithms.} Prior work establishes optimal trade-offs between
consistency and robustness for several classical online problems~\cite{weiZhang20}. Even
algorithms achieving optimal trade-offs can suffer substantial performance losses under small
prediction errors~\cite{elenter24}. Recent work further investigates the interplay between
consistency, robustness, and smoothness~\cite{benomarPerchet25,benomarEtAl25}. In online
resource allocation, algorithms use predictions of agents' total values to maximize Nash
social welfare for divisible goods~\cite{banerjee22} and to achieve proportional fairness for
public goods~\cite{banerjee23}. For indivisible goods, predictions inform the design of
truthful mechanisms for approximate MMS allocations~\cite{cohen24}.

\medskip\noindent
\textbf{Online fair division.} Against an adaptive adversary, no online algorithm can guarantee
a positive approximation factor independent of $m$ for a broad range of fairness notions,
including PROP1, MMS, EF1, and EFX~\cite{ntg}. For PROP1, a deterministic online algorithm
achieves an approximation factor of $\Omega(1/\ln(nm))$~\cite{dusun}. Against an oblivious
adversary, randomization allows PROP1 guarantees independent of $m$. For any fixed $a>0$ and
sufficiently large $n$, randomized algorithms achieve PROP1 approximation factors of
$\Omega(1/\ln n)$~\cite{choo}, $\Omega(1/\ln\ln n)$~\cite{cohen26}, and
$\Omega(1)$~\cite{chenLong26}, each with probability at least $1-n^{-a}$.

\medskip\noindent
\textbf{Online fair division with advance information.} Prior work considers settings in which
each agent's total value is known in advance~\cite{chenTan26,npt,zbw}.
Several papers study PROP1 with predictions of each agent's maximum item value
(MIV)~\cite{choo,dusun,ntg}. Other algorithms use exact or approximate information about each
agent's MMS~\cite{bef,cz}. Accurate frequency predictions suffice to attain every feasible
offline share online~\cite{npt}, and their implications for envy-based fairness have also been
studied~\cite{ntf}. Another approach to online EFX uses predictions indexed by arrival
position~\cite{mp}. While previous work considers various forms of advance
information and assumptions on prediction accuracy, we focus on characterizing the optimal
dependence of fairness guarantees on the two-sided multiplicative prediction error without
assuming any prior knowledge of its size.

\section{Model and Preliminaries}\label{sec:model}

Let $N=\{1,\ldots,n\}$ be a set of $n\ge2$ agents and $M$ a set of $m\ge1$ indivisible goods. Each
agent $i$ has a nonnegative additive valuation $v_i$, so $v_i(S)=\sum_{g\in S}v_i(g)$ for every
$S\subseteq M$. We write $T_i=v_i(M)$ for agent $i$'s total value and $v=(v_i)_{i\in N}$ for the
valuation profile.

\medskip\noindent
\textbf{Online allocation.} Goods arrive one at a time in an arbitrary order. Upon the arrival of
a good $g$, the algorithm observes its actual value $v_i(g)$ to every agent $i$ and must
immediately and irrevocably assign it to one agent. An allocation $A=(A_1,\ldots,A_n)$ is a
partition of $M$ into $n$ possibly empty bundles, where $A_i$ denotes the bundle assigned to agent
$i$. We evaluate fairness on the final allocation.

Throughout this paper, we consider only deterministic online algorithms. We allow an adaptive
adversary to choose each arriving good and its values based on the previous goods and their
assignments, subject to any information announced in advance. Unless otherwise specified, ties are
broken in favor of the agent with the smallest index.

\medskip\noindent
\textbf{Predictions.} In our two main prediction models, the algorithm receives the following
information before the first good arrives.

\begin{itemize}
\item \textbf{Total-value predictions.} The algorithm receives a prediction $\widehat T_i\ge0$ of
each agent $i$'s total value $T_i$. The set of goods and the number of arrivals are unknown.
\item \textbf{Item-value predictions.} The algorithm receives the set $M$ and a prediction
$p_i(g)\ge0$ of $v_i(g)$ for every agent $i$ and every good $g$. Upon the arrival of each good,
the algorithm knows which predictions correspond to it. We write $p=(p_i)_{i\in N}$ and
$p_i(S)=\sum_{g\in S}p_i(g)$ for every $S\subseteq M$.
\end{itemize}

In both models, the arrival order is unknown unless explicitly stated otherwise.

\medskip\noindent
\textbf{Prediction error.} For a prediction $\widehat x$ and its corresponding actual value $x$,
we define the two-sided multiplicative error as $\operatorname{err}(\widehat x,x)=\max\{\widehat
x/x,x/\widehat x\}$. The error is one if both values are zero and infinite if exactly one is zero.

Under total-value predictions and item-value predictions, the prediction error of an input is
given, respectively, by
\[
\max_{i\in N}\operatorname{err}(\widehat T_i,T_i),\qquad \max_{i\in N,\,g\in
M}\operatorname{err}(p_i(g),v_i(g)).
\]

We say that predictions are \emph{accurate} if the prediction error is one. Throughout the paper,
$E\ge1$ denotes an upper bound on the prediction error. Unless explicitly stated otherwise, the
algorithm does not know $E$.

Under item-value predictions with error at most $E<\infty$, additivity implies that $p_i(S)/E\le
v_i(S)\le E p_i(S)$ for every $i\in N$ and $S\subseteq M$.

\medskip\noindent
\textbf{Fairness notions.} Let $\Pi_n(M)$ denote the set of partitions of $M$ into $n$ possibly
empty bundles. The maximin share (MMS) of agent $i$~\cite{budish11} is
\[
\mathrm{MMS}_i(v)
=
\max_{(B_1,\ldots,B_n)\in\Pi_n(M)}
\min_{j\in N}v_i(B_j).
\]

For a nonnegative additive valuation $u$ on $M$, the truncated proportional share (TPS)~\cite{feige} is
\[
\mathrm{TPS}_n(u)
=
\max\left\{
x\ge0:
\sum_{g\in M}\min\{u(g),x\}\ge nx
\right\}.
\]

Let $0\le\alpha\le1$. An allocation $A$ achieves approximation factor $\alpha$ for a fairness
notion if the corresponding condition below holds for every agent $i\in N$.

\begin{itemize}
\item \textbf{$\alpha$-PROP1 (proportionality up to one good).} Either $A_i=M$, or there exists
a good $g\in M\setminus A_i$ such that $v_i(A_i\cup\{g\})\ge\alpha T_i/n$.
\item \textbf{$\alpha$-MMS (maximin share).} $v_i(A_i)\ge\alpha\,\mathrm{MMS}_i(v)$.
\item \textbf{$\alpha$-TPS (truncated proportional share).} $v_i(A_i)\ge\alpha\,\mathrm{TPS}_n(v_i)$.
\item \textbf{$\alpha$-EF1 (envy-freeness up to one good).} For every agent $j\ne i$ with
$A_j\ne\varnothing$, there exists a good $g\in A_j$ such that $v_i(A_i)\ge\alpha
v_i(A_j\setminus\{g\})$.
\item \textbf{$\alpha$-EFX (envy-freeness up to any good).} For every agent $j\ne i$ and every
good $g\in A_j$ with $v_i(g)>0$, we have $v_i(A_i)\ge\alpha v_i(A_j\setminus\{g\})$.
\end{itemize}

Under nonnegative additive valuations, the following implications hold for every
$0<\alpha\le1$~\cite{feige,ntg}.
\[
\begin{aligned}
\alpha\text{-EFX}
&\implies\alpha\text{-EF1}
\implies\alpha\text{-PROP1},\\
\alpha\text{-TPS}
&\implies\alpha\text{-MMS}
\implies\alpha\text{-PROP1}.
\end{aligned}
\]

\medskip\noindent
\textbf{Consistency, smoothness, and robustness.} For a given fairness notion, the approximation
factor achieved on an input is the largest $\alpha$ for which the resulting allocation satisfies
the corresponding requirement. We evaluate a fixed online algorithm along three dimensions.

\begin{itemize}
\item \textbf{Consistency.} An algorithm is $c$-consistent if it achieves an approximation factor
of at least $c$ whenever all predictions are accurate.
\item \textbf{Smoothness.} The smoothness of an algorithm is its worst-case approximation factor
over all inputs with prediction error at most $E$, expressed as a function of $E$.
\item \textbf{Robustness.} The robustness of an algorithm is its worst-case approximation factor
over all inputs with arbitrary predictions, including those of infinite error. This guarantee may
depend on $n$ and $m$.
\end{itemize}

Unless otherwise specified, worst-case approximation factors are defined as infima over all finite
inputs satisfying the stated restrictions. When the prediction error bound is unknown, a single
fixed algorithm must satisfy its guarantees simultaneously for every finite $E\ge1$.

\section{PROP1 with Total-Value Predictions}\label{sec:prop}

A prediction $\widehat T_i$ of agent $i$'s total value gives the algorithm an estimate $\widehat
T_i/n$ of her proportional share. If a valid error bound $E$ is given in advance, each positive
prediction yields the interval $\widehat T_i/E\le T_i\le E\widehat T_i$. Neoh et al.~\cite{npt} show that
given valid intervals for the agents' total values, their algorithm guarantees a PROP1 factor
of at least the minimum ratio of the lower endpoint to the upper endpoint. Applying their result gives
$E^{-2}$-PROP1. Agents with zero predictions have zero total value and can be ignored.

This dependence is tight for their algorithm. Suppose every predicted total is $1$ and each of the
$m$ goods is worth $E/m$ to every agent. Their algorithm scales each agent's values by dividing
them by the lower endpoint $1/E$. Before each assignment, it removes any active agent whose
current bundle alone is worth at least $1/(nE)$ in the original units. If the active set becomes
empty, all remaining goods go to agent $1$. Thus, for each $i\ne1$, her final bundle is worth at
most $1/(nE)+E/m$, and an outside good adds at most $E/m$. Since her total value is $E$, her
PROP1 factor is at most $E^{-2}+2n/m$, which tends to $E^{-2}$ as $m$ grows.

We improve upon this dependence on $E$ without knowing either the prediction error bound or the
number of goods. For fixed $n$ and any fixed consistency requirement $0<c<1$,
Section~\ref{sec:prop-algorithm} gives a deterministic $c$-consistent online algorithm that
simultaneously achieves $\Omega(1/\ln\ln E)$-smoothness and $\Omega(1/\ln m)$-robustness.
Section~\ref{sec:prop-bounds} shows that both guarantees are asymptotically optimal and that
requiring exact consistency strictly worsens both rates.

\subsection{An algorithm with near-perfect consistency}\label{sec:prop-algorithm}

\begin{theorem}\label{prop:upper}
For every $0<\varepsilon\le\frac{1}{2}$, there is a deterministic online algorithm for total-value
predictions with the following properties. The algorithm receives neither the number of goods nor
an error bound.

\begin{enumerate}
\item \textbf{Consistency.} With accurate predictions it achieves $(1-\varepsilon)$-PROP1.
\item \textbf{Smoothness.} With two-sided prediction error at most $E$, it achieves
$\Omega_{n,\varepsilon}\!\left(\frac{1}{\ln\ln E}\right)$-PROP1 as $E\to\infty$.
\item \textbf{Robustness.} With arbitrary predictions it achieves
$\Omega_{\varepsilon}\!\left(\frac{1}{\ln(nm)}\right)$-PROP1.
\end{enumerate}
\end{theorem}

\noindent
\textbf{Normalization.} For each agent $i$ with $\widehat T_i>0$, we divide both her predicted total
and her value for each good by $\widehat T_i$. Agents with zero predictions retain their original
values. This normalization preserves both the prediction error and the PROP1 approximation factor.
Throughout this subsection, we use $v_i$ and $\widehat T_i$ to denote the normalized valuation
and prediction, respectively, so that $\widehat T_i\in\{0,1\}$.

\medskip\noindent
\textbf{Algorithmic idea.} As long as no agent's cumulative value exceeds her predicted total,
the algorithm must account for two possibilities. Future arrivals may bring each agent's total
value up to her prediction, or the input may end with only a small fraction of the predicted
value realized. To ensure consistency in the first case, we maintain a quota for each agent
that tracks her progress toward $(1-\varepsilon)$-PROP1, taking into account her most valuable
outside good. To protect against the second possibility, we use a potential function to control
each agent's shortfall relative to the value of the goods seen so far. The algorithm chooses
the recipient of each good by minimizing a total score that combines the quotas and the
potentials. Once an arriving good causes some agent's cumulative value to exceed her prediction,
the algorithm drops the quotas and uses only the potential function, starting with that good.

\medskip\noindent
\textbf{The two phases.} Within each phase, let $t$ be the number of goods processed so far. For
each agent $i$, let $S_i$ be her total value for these goods, $X_i$ her value for the goods she
received, and $B_i$ her highest value for a good assigned to another agent. Set $B_i=0$ if there
is no such good, and write $F_i=X_i+B_i$.

The algorithm starts in Phase 1. Before allocating an arriving good $g$ in this phase, it checks whether
\[
S_i+v_i(g)>\widehat T_i
\quad\text{for some }i.
\]

The first good satisfying this condition starts Phase 2. The algorithm resets $t$ and all
$S_i,X_i,B_i$ to zero before allocating that good. The strict inequality ensures that the entire
input remains in Phase 1 when predictions are accurate.

\medskip\noindent
\textbf{Phase 1 quotas.} For each agent $i$ with a positive prediction, define her quota by
\begin{equation}
z_i=
\begin{cases}
\displaystyle\frac{\frac{1-\varepsilon}{n}-X_i}{1-S_i+B_i},
& F_i<\frac{1-\varepsilon}{n},\\
0,& F_i\ge\frac{1-\varepsilon}{n}.
\end{cases}
\label{eq:quota}
\end{equation}

A positive numerator over a zero denominator has value $+\infty$. Set $z_i=0$ for an agent with a
zero prediction.

Keeping $\sum_i z_i\le1$ suffices for consistency. Indeed, if $S_i=1$ and
$F_i<\frac{1-\varepsilon}{n}$, then the numerator in $z_i$ exceeds $B_i$, while the denominator
equals $B_i$. This would give $z_i>1$.

Whenever $\sum_j z_j\le1$, we can choose a comparison distribution that gives each agent $i$
receiving probability at least $z_i$. Our bound on the potential uses a receiving probability of
at least $\frac{1}{4n}$. For an agent with a positive prediction, the quota supplies this
probability whenever $F_i<\frac{1}{4n}$. Indeed, $X_i\le F_i$, $1-S_i+B_i\le1$, and
$\varepsilon\le\frac12$ give $z_i\ge\frac{1-\varepsilon}{n}-X_i\ge\frac{1}{2n}-X_i>\frac{1}{4n}$.

Once $F_i$ reaches $\frac{1}{4n}$, the quota alone need no longer supply this probability. By
then, however, the agent already satisfies $F_i\ge\frac{S_i}{4n}$ for the rest of Phase 1, since
$F_i$ is nondecreasing and $S_i\le1$. We therefore drop the potential from her score at this
threshold and continue to evaluate her quota by~\eqref{eq:quota}.

\medskip\noindent
\textbf{The potential.} If another agent receives $g$, then $S_i$ increases by $v_i(g)$ and $B_i$
becomes $\max\{B_i,v_i(g)\}$. Thus $S_i-B_i$ increases by exactly $\min\{B_i,v_i(g)\}$. If $i$
receives $g$, then $S_i-B_i$ and $X_i$ both increase by $v_i(g)$. These updates motivate the
choice
\[
D_i=\frac{S_i-B_i}{8n}-X_i.
\]

When $i$ misses $g$, the increase in $D_i$ is at most $\frac{B_i}{8n}$, even if $g$ sets a new
outside maximum. This allows us to use $B_i$ as the scale in the exponential $e^{D_i/B_i}$.

For $t\ge1$, define
\[
u_t=\frac{1}{t(t+1)},\qquad
w(r)=\frac{1}{(2+|r|)^2},\qquad
W(r)=\frac{1}{2}\left(1-\frac{r}{2+|r|}\right).
\]

For $B_i>0$, put $r_i=\ln(8nB_i)$. Both phases use the potential
\[
\Psi_{i,t}
=\frac{\bigl(u_t+w(r_i)\bigr)e^{D_i/B_i}+W(r_i)}{2n}.
\]

When $B_i=0$, set $\Psi_{i,t}=\frac{1}{2n}$. This convention also gives the initial potential at $t=0$.

The weight $u_t$ gives the bound in terms of the number of goods. The weight $w(r_i)$ gives the
double-logarithmic dependence on prediction error, with $\frac{dW}{dr}=-w(r)$ used to control
changes in scale.

With the Phase 1 quota $z_i$ defined in~\eqref{eq:quota}, agent $i$'s score is
\[
Q_{i,t}(S_i,X_i,B_i)=
\begin{cases}
\displaystyle
z_i+\varepsilon\mathbf{1}_{\left\{F_i<\frac{1}{4n}\right\}}\Psi_{i,t},
&\text{in Phase 1 if }\widehat T_i=1,\\
0,&\text{in Phase 1 if }\widehat T_i=0,\\
\Psi_{i,t},&\text{in Phase 2}.
\end{cases}
\]

When evaluating a possible assignment, the quota, the threshold condition, and the potential are
all evaluated at the resulting state.

\medskip\noindent
\textbf{Choice of recipient.} The algorithm gives $g$ to an agent whose receipt minimizes the
resulting total score. Let $Q_i^{\mathrm{win}}$ be agent $i$'s score if she receives $g$, and let
$Q_i^{\mathrm{lose}}$ be her score if another agent receives it. With
$\Delta_i=Q_i^{\mathrm{win}}-Q_i^{\mathrm{lose}}$, the total score when $k$ receives $g$ is
\[
Q_k^{\mathrm{win}}+\sum_{i\ne k}Q_i^{\mathrm{lose}}
=\sum_iQ_i^{\mathrm{lose}}+\Delta_k.
\]

The sum on the right is common to all candidates, so it suffices to minimize $\Delta_k$.

\begin{algorithm}[H]
\caption{Online allocation with total-value predictions}\label{alg:total-values}
\small
\begin{algorithmic}
\State $\mathit{phase}\gets 1$, $t\gets 0$
\State $(S_i,X_i,B_i)\gets(0,0,0)$ for every $i\in N$
\For{each arriving good $g$}
    \If{$\mathit{phase}=1$ and $S_i+v_i(g)>\widehat T_i$ for some $i\in N$}
        \State $\mathit{phase}\gets 2$, $t\gets 0$
        \State $(S_i,X_i,B_i)\gets(0,0,0)$ for every $i\in N$
    \EndIf
    \State $t\gets t+1$
    \ForAll{$i\in N$}
        \State $Q_i^{\mathrm{win}}\gets
            Q_{i,t}\bigl(S_i+v_i(g),\,X_i+v_i(g),\,B_i\bigr)$
        \State $Q_i^{\mathrm{lose}}\gets
            Q_{i,t}\bigl(S_i+v_i(g),\,X_i,\,\max\{B_i,v_i(g)\}\bigr)$
        \State $\Delta_i\gets Q_i^{\mathrm{win}}-Q_i^{\mathrm{lose}}$
    \EndFor
    \State Choose $k\in\operatorname*{arg\,min}_{i\in N}\Delta_i$ and assign $g$ to $k$
    \State $S_i\gets S_i+v_i(g)$ for every $i\in N$
    \State $X_k\gets X_k+v_k(g)$
    \State $B_i\gets\max\{B_i,v_i(g)\}$ for every $i\ne k$
\EndFor
\end{algorithmic}
\end{algorithm}

The algorithm evaluates two scores per agent and uses $O(n)$ elementary operations per arriving good.

\medskip\noindent
\textbf{Proof overview.} At each step, we compare the algorithm's choice with a distribution over
recipients of the current good. Under this distribution, the expected increase in total score at
step $t$ is at most $\frac{\varepsilon u_t}{2}$ in Phase 1 and $\frac{u_t}{2}$ in Phase 2. The
algorithm minimizes the resulting total score, so the same bounds hold for its actual increase.
Phase 1 starts with total score at most $1-\frac{\varepsilon}{2}$, and Phase 2 starts with total
score $\frac12$. Since $\sum_{t\ge1}u_t=1$, the total score stays at most one in each phase. In
Phase 1 the quotas are nonnegative and each quota is bounded by its agent's score, so
$z_i\le\sum_j z_j\le\sum_j Q_{j,t}\le1$. With accurate predictions, every good remains in Phase 1
and every agent of positive total value finishes with $S_i=1$. If
$F_i=X_i+B_i<\frac{1-\varepsilon}{n}$, the numerator of her quota would then exceed its
denominator $B_i$, contradicting $z_i\le1$. This proves consistency.

For smoothness and robustness, we bound $F_i$ relative to the value agent $i$ sees in each phase.
In Phase 1, the potential protects agents below the threshold $\frac{1}{4n}$, while those who
reach it already satisfy $F_i\ge\frac{S_i}{4n}$. This last bound relies on $S_i\le1$. Once a
cumulative value exceeds its prediction, Phase 2 therefore tracks the potential for every agent.
For each agent of positive total value, consider a phase containing at least half of that value.
Her final $F_i$ is at least as large as her $F_i$ in the chosen phase. Under two-sided prediction
error at most $E$, her normalized total in that phase lies between $\frac{1}{2E}$ and $E$. The
scale weight $w(r_i)$ decays quadratically in the logarithmic scale $\lvert r_i\rvert$, so taking
logarithms of the potential bound gives a doubly logarithmic loss in $E$ for fixed
$n,\varepsilon$. This yields smoothness. For arbitrary predictions, the time weight
$u_t=\frac{1}{t(t+1)}$ bounds the same exponential term. Since $t\le m$, this gives an
$O_\varepsilon(\ln(nm))$ loss and hence robustness.

Let $g$ be the $t$-th good in the current phase. In the following two lemmas, fix the state before
$g$ is allocated and the observed values of $g$. For each agent $i$, let $S_i,X_i,B_i$ denote her
current state and $S_i',X_i',B_i'$ her state under a candidate assignment. In either outcome
$S_i'=S_i+v_i(g)$, while
\[
(X_i',B_i')=
\begin{cases}
\bigl(X_i+v_i(g),B_i\bigr), & \text{if \(i\) receives \(g\)},\\
\bigl(X_i,\max\{B_i,v_i(g)\}\bigr), & \text{if another agent receives \(g\)}.
\end{cases}
\]

We use a prime for quantities evaluated at the candidate state. In particular, $F_i'=X_i'+B_i'$
and $D_i'=\frac{S_i'-B_i'}{8n}-X_i'$. Write $\Psi_i'$ and $Q_i'$ for the potential and score of
agent $i$ at time $t$ under this assignment, and $z_i'$ for her resulting quota in Phase 1. The
quantities $\Psi_{i,t}$ and $Q_{i,t}$ denote the values attained after the algorithm makes its
choice.

For a distribution $\pi$ over candidate recipients, let $\mathbb E_\pi$ and $\Pr_\pi$ denote
expectation and probability with respect to a recipient drawn from $\pi$. Under this comparison,
agent $i$ receives $g$ with probability $\pi_i$. The draw and the resulting expectations are used
only in the analysis. The algorithm itself is deterministic and assigns $g$ to an agent minimizing
$\Delta_i$.

\begin{lemma}\label{prop:potential}
Fix an agent $i$ and a comparison distribution $\pi$ with $\pi_i\ge\frac{1}{4n}$. If $B_i>0$, then
\begin{equation}
\mathbb E_\pi\!\left(e^{D_i'/B_i}\right)\le e^{D_i/B_i}.
\label{eq:fixed-scale}
\end{equation}

For every $B_i\ge0$,
\begin{equation}
\mathbb E_\pi(\Psi_i')
\le \Psi_{i,t-1}+\frac{u_t}{2n}.
\label{eq:potential}
\end{equation}
\end{lemma}

\begin{proof}
To prove~\eqref{eq:fixed-scale}, suppose $B_i>0$ and let
$d=\min\!\left\{\frac{v_i(g)}{B_i},1\right\}$. If another agent receives $g$, then $S_i-B_i$
increases by $\min\{v_i(g),B_i\}=B_i d$, so $D_i'=D_i+\frac{B_i d}{8n}$. If $i$ receives $g$, then
$S_i-B_i$ and $X_i$ both increase by $v_i(g)$, so $D_i'=D_i-\left(1-\frac{1}{8n}\right)v_i(g)$.
Since $v_i(g)\ge B_i d$, these two outcomes give
\[
\begin{aligned}
\frac{\mathbb E_\pi\!\left(e^{D_i'/B_i}\right)}{e^{D_i/B_i}}
&\le (1-\pi_i)e^{d/(8n)}
   +\pi_i e^{-\left(1-\frac{1}{8n}\right)d}\\
&=e^{d/(8n)}\bigl(1-\pi_i(1-e^{-d})\bigr)\\
&\le e^{d/(8n)}\left(1-\frac{\pi_i d}{2}\right)\\
&\le \exp\!\left(\frac{d}{8n}-\frac{\pi_i d}{2}\right)\\
&\le1.
\end{aligned}
\]

For the first inequality after the equality, concavity gives $1-e^{-d}\ge (1-e^{-1})d\ge\frac d2$
for $0\le d\le1$. The next inequality uses $1-y\le e^{-y}$, and the last uses
$\pi_i\ge\frac{1}{4n}$. This proves~\eqref{eq:fixed-scale}.

To prove~\eqref{eq:potential}, first consider $B_i>0$, so $B_i'\ge B_i>0$ in either outcome. Fix
one outcome and write $r_i'=\ln(8nB_i')$. This outcome determines both $D_i'$ and $B_i'$. We first
show that using the larger scale $B_i'$ with this same value of $D_i'$ gives
\begin{equation}
w(r_i')e^{D_i'/B_i'}+W(r_i')
\le w(r_i)e^{D_i'/B_i}+W(r_i).
\label{eq:larger-scale}
\end{equation}

To see this, let $s>0$ vary with $D_i'$ fixed, and write $r=\ln(8ns)$ and $x=D_i'/s$. Then
$\frac{dx}{dr}=-x$. For $r\ne0$, the definitions of $w$ and $W$ give
\begin{equation}
\frac{dW}{dr}=-w(r),
\qquad
\left|\frac{dw}{dr}\right|
=\frac{2}{(2+|r|)^3}\le w(r).
\label{eq:derivatives}
\end{equation}

It follows from~\eqref{eq:derivatives} that
\[
\begin{aligned}
\frac{d}{dr}\bigl(w(r)e^x+W(r)\bigr)
&=e^x\left(\frac{dw}{dr}-xw(r)\right)-w(r)\\
&\le w(r)\bigl((1-x)e^x-1\bigr)\\
&\le0,
\end{aligned}
\]
where the last inequality uses $1-x\le e^{-x}$. The expression is continuous at $r=0$, so it is
nonincreasing over the whole real line. Since $r_i'\ge r_i$, this proves~\eqref{eq:larger-scale}.

For the time-dependent term, $B_i>0$ implies that a previous good in this phase had positive value
for $i$, so $t\ge2$ and $u_t\le u_{t-1}$. If $D_i'\ge0$, then $e^{D_i'/B_i'}\le e^{D_i'/B_i}$. If
$D_i'<0$, then $e^{D_i'/B_i'}\le1$. Thus in either outcome,
\begin{equation}
u_t e^{D_i'/B_i'}
\le u_{t-1}e^{D_i'/B_i}+u_t.
\label{eq:time-weight}
\end{equation}

Applying~\eqref{eq:time-weight} to the time-dependent term and~\eqref{eq:larger-scale} to the
scale-dependent term gives a bound for each candidate assignment. Taking the average under $\pi$,
we obtain
\[
\begin{aligned}
2n\,\mathbb E_\pi(\Psi_i')
&=\mathbb E_\pi\!\left(u_t e^{D_i'/B_i'}\right)
  +\mathbb E_\pi\!\left(w(r_i')e^{D_i'/B_i'}+W(r_i')\right)\\
&\le \mathbb E_\pi\!\left(u_{t-1}e^{D_i'/B_i}+u_t\right)
  +\mathbb E_\pi\!\left(w(r_i)e^{D_i'/B_i}+W(r_i)\right)\\
&=\bigl(u_{t-1}+w(r_i)\bigr)
  \mathbb E_\pi\!\left(e^{D_i'/B_i}\right)+W(r_i)+u_t\\
&\le \bigl(u_{t-1}+w(r_i)\bigr)e^{D_i/B_i}+W(r_i)+u_t\\
&=2n\,\Psi_{i,t-1}+u_t.
\end{aligned}
\]

The second inequality is~\eqref{eq:fixed-scale}. This proves~\eqref{eq:potential} when $B_i>0$.

It remains to consider $B_i=0$. In this case $\Psi_{i,t-1}=\frac{1}{2n}$. If $B_i'=0$, the same
convention at the candidate state gives $\Psi_i'=\frac{1}{2n}$. If $B_i'>0$, then $g$ is the first
good of positive value to $i$ in this phase that another agent receives. Hence $S_i=X_i$,
$B_i'=v_i(g)$, and
\[
D_i'=\frac{S_i+v_i(g)-v_i(g)}{8n}-X_i
=-\left(1-\frac{1}{8n}\right)X_i\le0.
\]

We also have $w(r)+W(r)\le1$ for every $r$. Indeed,~\eqref{eq:derivatives} gives, for $r\ne0$,
\[
\frac{d}{dr}\bigl(w(r)+W(r)\bigr)
=\frac{dw}{dr}-w(r)\le0.
\]

The sum is continuous at zero and tends to $1$ as $r\to-\infty$. Thus, when $B_i'>0$, writing
$r_i'=\ln(8nB_i')$ and using $e^{D_i'/B_i'}\le1$, we obtain
\[
2n\,\Psi_i'
=\bigl(u_t+w(r_i')\bigr)e^{D_i'/B_i'}+W(r_i')
\le u_t+w(r_i')+W(r_i')
\le 1+u_t.
\]

Averaging the two cases under $\pi$, we conclude that
\[
\begin{aligned}
2n\,\mathbb E_\pi(\Psi_i')
&\le \Pr_\pi(B_i'=0)+(1+u_t)\Pr_\pi(B_i'>0)\\
&=1+u_t\Pr_\pi(B_i'>0)\\
&\le 1+u_t
=2n\,\Psi_{i,t-1}+u_t.
\end{aligned}
\]

This proves~\eqref{eq:potential} also when $B_i=0$.
\end{proof}

Lemma~\ref{prop:potential} controls the entire score in Phase 2. In Phase 1, we also need to bound
the expected quota after the next assignment.

\begin{lemma}\label{prop:score}
After the algorithm has allocated $t\ge0$ goods in either phase, its total score satisfies
\[
\sum_{i\in N}Q_{i,t}\le1.
\]
\end{lemma}

\begin{proof}
We prove by induction that
\begin{equation}
\sum_{i\in N}Q_{i,t}
\le
\begin{cases}
\displaystyle 1-\frac{\varepsilon}{2(t+1)}, & \text{in Phase 1},\\
\displaystyle 1-\frac{1}{2(t+1)}, & \text{in Phase 2}.
\end{cases}
\label{eq:score-induction}
\end{equation}

At the start of Phase 1, each agent with a positive prediction has quota $\frac{1-\varepsilon}{n}$
and additional score $\frac{\varepsilon}{2n}$. Agents with zero predictions have score zero. The
initial total is therefore at most $1-\frac{\varepsilon}{2}$. At the start of Phase 2, the
algorithm resets all states, so each agent has score $\Psi_{i,0}=\frac{1}{2n}$ and the total is
$\frac12$. This proves~\eqref{eq:score-induction} for $t=0$.

Suppose~\eqref{eq:score-induction} holds after the first $t-1$ goods of the current phase. The
algorithm assigns the next good $g$ to an agent minimizing
$\Delta_k=Q_k^{\mathrm{win}}-Q_k^{\mathrm{lose}}$. Hence, for every comparison distribution $\pi$,
its actual total score satisfies
\begin{equation}
\begin{aligned}
\sum_{i\in N}Q_{i,t}
&=\sum_{i\in N}Q_i^{\mathrm{lose}}+\min_{k\in N}\Delta_k\\
&\le \sum_{i\in N}Q_i^{\mathrm{lose}}+\sum_{i\in N}\pi_i\Delta_i\\
&=\sum_{i\in N}
  \left(\pi_iQ_i^{\mathrm{win}}+(1-\pi_i)Q_i^{\mathrm{lose}}\right)
=\sum_{i\in N}\mathbb E_\pi(Q_i').
\end{aligned}
\label{eq:comparison}
\end{equation}

The inequality holds because the minimum of the $\Delta_k$ is at most their weighted average.

In Phase 2, use the uniform comparison distribution. Each agent has
$\pi_i=\frac1n\ge\frac{1}{4n}$, so~\eqref{eq:potential} applies to every agent. Since
$Q_i'=\Psi_i'$ in this phase,~\eqref{eq:comparison} gives
\[
\begin{aligned}
\sum_{i\in N}Q_{i,t}
&\le \sum_{i\in N}\mathbb E_\pi(Q_i')
 =\sum_{i\in N}\mathbb E_\pi(\Psi_i')\\
&\le \sum_{i\in N}\left(\Psi_{i,t-1}+\frac{u_t}{2n}\right)\\
&=\sum_{i\in N}Q_{i,t-1}+\frac{u_t}{2}\\
&\le 1-\frac{1}{2t}+\frac{u_t}{2}
 =1-\frac{1}{2(t+1)}.
\end{aligned}
\]

The last line uses~\eqref{eq:score-induction} at time $t-1$ and the identity
$u_t=\frac1t-\frac1{t+1}$. This proves~\eqref{eq:score-induction} in Phase 2.

Now suppose $g$ is processed in Phase 1. The quota $z_i$ before the assignment satisfies $z_i\le
Q_{i,t-1}$. By~\eqref{eq:score-induction} at time $t-1$,
\[
\sum_{i\in N}z_i
\le\sum_{i\in N}Q_{i,t-1}
\le1-\frac{\varepsilon}{2t}<1.
\]

We can therefore choose a comparison distribution $\pi$ with $\pi_i\ge z_i$ for every agent $i$.
We will show that
\begin{equation}
\mathbb E_\pi(Q_i')
\le Q_{i,t-1}+\frac{\varepsilon u_t}{2n}
\qquad\text{for every }i\in N.
\label{eq:phase-one-score}
\end{equation}

\begin{claim}\label{clm:quota}
For every agent \(i\), \(\mathbb E_\pi(z_i')\le z_i\).
\end{claim}

\begin{proof}[Proof of Claim~\ref{clm:quota}]
If \(\widehat T_i=0\), then \(z_i=z_i'=0\). If \(\widehat T_i=1\) and
\(F_i\ge\frac{1-\varepsilon}{n}\), then \(F_i'\ge F_i\) in either outcome, so again
\(z_i=z_i'=0\).

Suppose \(\widehat T_i=1\) and \(F_i<\frac{1-\varepsilon}{n}\). Write
\[
R=1-S_i,\qquad q=\frac{1-\varepsilon}{n}-X_i.
\]

Then \(q>B_i\). Since \(z_i=\frac{q}{R+B_i}\le1\), we also have \(q\le R+B_i\). If \(v_i(g)\ge
q\), then either \(i\) receives \(g\) or \(B_i'\ge v_i(g)\). In both outcomes,
\[
F_i'\ge X_i+v_i(g)\ge\frac{1-\varepsilon}{n},
\]
so \(z_i'=0\).

It remains to consider \(v_i(g)<q\). In this case \(R+B_i-v_i(g)\ge q-v_i(g)>0\). If \(i\)
receives \(g\), then \(B_i'=B_i\), giving
\[
z_i'\le\frac{q-v_i(g)}{R+B_i-v_i(g)}.
\]

Equality holds if her quota remains positive. If \(i\) misses \(g\), then \(X_i'=X_i\) and
\(B_i\le B_i'=\max\{B_i,v_i(g)\}<q\), so
\[
z_i'=\frac{q}{R+B_i'-v_i(g)}
\le\frac{q}{R+B_i-v_i(g)}.
\]

Weighting these two bounds by \(\pi_i\) and \(1-\pi_i\), respectively, gives
\[
\begin{aligned}
\mathbb E_\pi(z_i')
&\le \frac{\pi_i\bigl(q-v_i(g)\bigr)+(1-\pi_i)q}
              {R+B_i-v_i(g)}\\
&=\frac{q-\pi_i v_i(g)}{R+B_i-v_i(g)}\\
&\le\frac{q-z_i v_i(g)}{R+B_i-v_i(g)}
=z_i.
\end{aligned}
\]

The last line uses \(\pi_i\ge z_i\) and \(q=z_i(R+B_i)\).
\end{proof}

We now prove~\eqref{eq:phase-one-score}. An agent with a zero prediction has score zero throughout
Phase 1. For an agent with a positive prediction and $F_i\ge\frac{1}{4n}$, the inequality $F_i'\ge
F_i$ ensures that her score consists only of her quota in either outcome. Claim~\ref{clm:quota}
therefore gives
\[
\mathbb E_\pi(Q_i')=\mathbb E_\pi(z_i')\le z_i=Q_{i,t-1}.
\]

Finally, suppose $\widehat T_i=1$ and $F_i<\frac{1}{4n}$. Since $X_i\le F_i$, $1-S_i+B_i\le1$, and
$\varepsilon\le\frac12$, we have
\[
\pi_i\ge z_i\ge\frac{1-\varepsilon}{n}-X_i
\ge\frac{1}{2n}-X_i
>\frac{1}{4n}.
\]

Thus~\eqref{eq:potential} of Lemma~\ref{prop:potential} applies. In either candidate assignment,
$Q_i'\le z_i'+\varepsilon\Psi_i'$, since reaching the threshold removes the nonnegative potential
term. Using Claim~\ref{clm:quota} and~\eqref{eq:potential}, we obtain
\[
\mathbb E_\pi(Q_i')
\le z_i+\varepsilon\left(\Psi_{i,t-1}+\frac{u_t}{2n}\right)
=Q_{i,t-1}+\frac{\varepsilon u_t}{2n}.
\]

This proves~\eqref{eq:phase-one-score}.

The algorithm chooses a recipient minimizing the resulting total score. Its actual score is
therefore at most the average under $\pi$, as expressed in~\eqref{eq:comparison}.
Applying~\eqref{eq:phase-one-score} and then the induction hypothesis gives
\[
\begin{aligned}
\sum_{i\in N}Q_{i,t}
&\le\sum_{i\in N}\mathbb E_\pi(Q_i')\\
&\le\sum_{i\in N}Q_{i,t-1}+\frac{\varepsilon u_t}{2}\\
&\le1-\frac{\varepsilon}{2t}+\frac{\varepsilon u_t}{2}
=1-\frac{\varepsilon}{2(t+1)},
\end{aligned}
\]
where the equality uses $u_t=\frac1t-\frac1{t+1}$. This proves~\eqref{eq:score-induction} in Phase
1 and completes the proof of Lemma~\ref{prop:score}.
\end{proof}

We now use Lemma~\ref{prop:score} to derive lower bounds on $F_i$. The two weights in $\Psi_{i,t}$
give estimates in terms of the number of goods processed and the total value observed in the
current phase.

\begin{lemma}\label{prop:phase-bound}
Suppose that $t\ge1$ goods have been allocated in the current phase. For each agent $i$ with
$S_i>0$, let $\sigma_i=\max\{S_i,1/S_i\}$. Then
\[
F_i=\Omega\!\left(
\frac{S_i/n}
{1+\ln(n/\varepsilon)+\min\{\ln t,\ln\ln(e+\sigma_i)\}}
\right).
\]
\end{lemma}

\begin{proof}
Fix $i$ and omit her subscript. If $B=0$, the agent has received every good of positive value to
her in this phase, so $F=X=S$. In Phase 1, $S>0$ implies that the agent's prediction is positive,
and the switching rule gives $S\le1$. If $F\ge\frac{1}{4n}$, then $F\ge\frac{S}{4n}$, which proves
the required bound in this case.

In the remaining Phase 1 case, the score includes $\varepsilon\Psi$. In Phase 2, the score equals
$\Psi$. Since $\varepsilon\le1$ and all scores are nonnegative, Lemma~\ref{prop:score} gives
$\varepsilon\Psi\le1$ in both cases.

We have $B>0$. Set $y=\frac{S}{8nB}$. If $y\le1$, then $F\ge B\ge\frac{S}{8n}$, so suppose $y>1$.
By the definition of $D$,
\[
\frac{S}{8n}=X+\frac{B}{8n}+D.
\]

Also, $\ln(y/2)\le y/2-1$ and $\ln2\le1$ give $\ln y\le y/2$. Hence $B\ln y\le By/2=S/(16n)$, and
\begin{equation}
\frac{S}{16n}
\le\frac{S}{8n}-B\ln y
=X+B\left(\frac1{8n}+\frac DB-\ln y\right).
\label{eq:logarithmic-bound}
\end{equation}

Consequently, any upper bound $L\ge0$ on $\frac DB-\ln y$ gives $\frac{S}{16n}\le(1+L)F$.

First, the time weight in $\varepsilon\Psi\le1$ gives $\varepsilon u_t e^{D/B}\le2n$. Since $y>1$,
\[
\begin{aligned}
\frac DB-\ln y
&\le \ln\left(\frac{2n}{\varepsilon u_t}\right)\\
&=\ln\left(\frac{2n}{\varepsilon}\right)+\ln\bigl(t(t+1)\bigr)\\
&\le\ln\left(\frac{4n}{\varepsilon}\right)+2\ln t.
\end{aligned}
\]

The equality uses $u_t=\frac1{t(t+1)}$, and the last inequality uses $t+1\le2t$.

Second, the scale weight gives $\varepsilon w(r)e^{D/B}\le2n$. Substituting $w(r)=1/(2+|r|)^2$ yields
\[
\frac DB-\ln y
\le\ln\left(\frac{2n}{\varepsilon}\right)+2\ln(2+|r|)-\ln y.
\]

Now $r=\ln(8nB)=\ln S-\ln y$, and $|\ln S|=\ln\sigma$. Therefore
\[
\begin{aligned}
2\ln(2+|r|)
&=2\ln\bigl(2+|\ln S-\ln y|\bigr)\\
&\le 2\ln\bigl(2+\ln\sigma+\ln y\bigr)\\
&=2\ln(2+\ln\sigma)
  +2\ln\left(1+\frac{\ln y}{2+\ln\sigma}\right)\\
&\le 2\ln(2+\ln\sigma)+\frac{2\ln y}{2+\ln\sigma}\\
&\le 2\ln(2+\ln\sigma)+\ln y.
\end{aligned}
\]

The first inequality uses the triangle inequality and $\ln y>0$. The last two use $\ln(1+x)\le x$
and $2+\ln\sigma\ge2$, respectively. The resulting $\ln y$ cancels the term $-\ln y$ in the scale
estimate. Since $2+\ln\sigma\le3\ln(e+\sigma)$, we obtain
\[
\frac DB-\ln y
\le \ln\left(\frac{2n}{\varepsilon}\right)
   +2\ln3+2\ln\ln(e+\sigma).
\]

Taking the smaller of the time and scale estimates for $L$ in~\eqref{eq:logarithmic-bound} proves the lemma.
\end{proof}

\begin{proof}[Proof of Theorem~\ref{prop:upper}]
In this proof, $F_i$ refers to the final allocation over all goods. We measure $T_i$ and $F_i$ in
the units fixed at the start of this subsection. This scaling preserves their ratio whenever
$T_i>0$. An agent with $T_i=0$ satisfies the PROP1 inequality automatically.

Suppose first that all predictions are accurate. Since valuations are nonnegative, no partial sum
exceeds its prediction. Every good is therefore allocated in Phase 1. Each agent with $T_i>0$
finishes with $S_i=T_i=1$. If $F_i<\frac{1-\varepsilon}{n}$, then
\[
\frac{1-\varepsilon}{n}-X_i>B_i.
\]

The denominator in~\eqref{eq:quota} is $1-S_i+B_i=B_i$, so $z_i>1$, with $z_i=+\infty$ if $B_i=0$.
This contradicts $z_i\le Q_{i,t}\le1$ by Lemma~\ref{prop:score}. Thus
$F_i\ge\frac{(1-\varepsilon)T_i}{n}$ for every agent, proving part 1.

For the other two guarantees, fix an agent $i$ with $T_i>0$. For $j\in\{1,2\}$, write
$S_i^{(j)},X_i^{(j)},B_i^{(j)},F_i^{(j)}$ for her final values within Phase $j$, taking them to be
zero in an empty phase. Her own values add across the two phases, and her largest outside value
over the entire input is the larger of the two phase maxima. Hence
\[
F_i=X_i^{(1)}+X_i^{(2)}+\max\{B_i^{(1)},B_i^{(2)}\}
\ge F_i^{(j)}
\qquad(j=1,2).
\]

Since $T_i=S_i^{(1)}+S_i^{(2)}$, choose a phase $j$ with
$S=S_i^{(j)}\ge T_i/2$. Let $t$ be its number of goods. Then $1\le t\le m$ and
\begin{equation}
\frac{T_i}{nF_i}\le\frac{2S}{nF_i^{(j)}}.
\label{eq:two-phases}
\end{equation}

Suppose the two-sided prediction error is at most $E<\infty$. Agent $i$ has a positive prediction,
so in the chosen units $1/E\le T_i\le E$. Since $T_i/2\le S\le T_i$, we have
\[
\frac{1}{2E}\le S\le E,
\qquad
\max\{S,1/S\}\le2E.
\]

Applying the scale estimate in Lemma~\ref{prop:phase-bound} to the chosen phase and
using~\eqref{eq:two-phases} gives
\[
\frac{T_i}{nF_i}
=O\!\left(1+\ln(n/\varepsilon)+\ln\ln(e+2E)\right).
\]

As $e+2E\le(e+E)^2$, we have $\ln\ln(e+2E)\le\ln2+\ln\ln(e+E)$. Thus for fixed $n$ and
$\varepsilon$, the algorithm achieves $\Omega_{n,\varepsilon}(1/\ln\ln E)$-PROP1 as $E\to\infty$.
This proves part 2.

Finally, allow arbitrary predictions. Applying the time estimate in Lemma~\ref{prop:phase-bound}
to the chosen phase and using~\eqref{eq:two-phases} and $t\le m$ gives
\[
\frac{T_i}{nF_i}
=O\!\left(1+\ln(n/\varepsilon)+\ln m\right).
\]

This argument also covers an agent with a zero prediction and positive total. By the switching
rule, every good of positive value to her is allocated in Phase 2. For $n\ge2$ and $m\ge1$, the
displayed bound is $O_\varepsilon(\ln(nm))$. The algorithm therefore achieves
$\Omega_\varepsilon(1/\ln(nm))$-PROP1, proving part 3.
\end{proof}

\subsection{Upper bounds}\label{sec:prop-bounds}

For fixed $n$, we establish matching upper bounds on smoothness and robustness for every fixed
consistency requirement $0<c<1$ (Theorem~\ref{prop:matching}) and strictly smaller upper bounds
under exact consistency (Theorem~\ref{prop:exact-lower}). Both
constructions proceed in rounds in which only two agents, $A$ and $B$, assign positive value to
the arriving goods. We use consistency on accurate completions to constrain which goods the
algorithm can allocate away from $A$. We design the rounds so that these constraints leave $B$
with only a small fraction of her proportional share, even after adding her most valuable outside
good.

\begin{theorem}\label{prop:matching}
Fix $n\ge2$ and $0<c<1$. For every deterministic $c$-consistent online algorithm with total-value
predictions, the following upper bounds hold.

\begin{enumerate}
\item \textbf{Smoothness.} With two-sided prediction error at most $E$, the worst-case PROP1
factor over finite inputs is $O_{n,c}(1/\ln\ln E)$.
\item \textbf{Robustness.} With arbitrary predictions, the worst-case PROP1 factor on $m$ goods is
$O_{n,c}(1/\ln m)$.
\end{enumerate}

For fixed $n$ and $c$, the smoothness and robustness bounds are tight.
\end{theorem}

\begin{proof}
Fix a deterministic $c$-consistent algorithm and let $K=\lceil4n/c\rceil$. For an integer $L\ge1$,
put $P=K^{L+1}$.

Give every agent the prediction $\widehat T_i=1$. Choose two agents $A$ and $B$. During the rounds
below, $A$'s values grow geometrically within each round, while $B$'s value stays fixed. We end a
round at the first good that $B$ receives. Thus, whenever $B$ receives a good, $A$ misses the most
valuable good of that round.

Write $S_i$ for agent $i$'s total value for the goods seen so far and $X_i$ for the value she has
received. Let $T_i$ be her total value for the full input and $F_i$ her final own value plus her
highest value for a good assigned to another agent. A pair gives the values of a good to $A$ and
$B$, respectively. Every other agent values the initial good and all goods in the rounds at zero.

Start with one good $(0,2^{-P})$. Whenever $S_A<1-1/K$, start a round and set $V=S_B$ at the
beginning of that round. Offer up to $L$ goods in order, with values
\[
\left(\frac{K^j}{P},V\right),\qquad j=0,\ldots,L-1.
\]

If $B$ receives a good, end the current round. If $B$ misses all $L$ goods, stop the rounds immediately.

A full round adds at most $\sum_{j=0}^{L-1}K^j/P<K^L/P=1/K$ to $S_A$. Since a round starts only
when $S_A<1-1/K$, we have $S_A<1$ throughout. Each good offered in a round is worth at least $1/P$
to $A$. Hence, after $q$ such goods, $q/P\le S_A<1$, so $q<P$. For $B$, the value $V$ of each new
good is at most her current total. Each good therefore increases $S_B$ by at most a factor of two,
giving
\[
2^{-P}\le S_B\le 2^q\,2^{-P}<1.
\]

Thus both agents have positive remaining predicted value.

Suppose that $B$ receives a good in every round. If she receives the good with index $j$, then $A$
can receive only goods preceding it in that round. Even if $A$ receives all of them, their
combined value is at most a $1/K$ fraction of the round total, since
\[
\sum_{h=0}^{j-1}\frac{K^h}{P}
=\frac1K\left(\sum_{h=0}^{j}\frac{K^h}{P}-\frac1P\right)
\le\frac1K\sum_{h=0}^{j}\frac{K^h}{P}.
\]

The initial good has value zero to $A$, so summing over rounds gives $X_A\le S_A/K$. In this case
the rounds end with $S_A\ge1-1/K$.

Append one good worth $1-S_A$ to $A$, $1-S_B$ to $B$, and one to every other agent. Every
prediction is now accurate. Before the completion, $A$'s own value was at most $S_A/K\le1/K$, and
the completion good is worth at most $1/K$ to her. Her final own value is therefore at most $2/K$.
Moreover, every earlier good is worth at most $K^{L-1}/P=1/K^2$ to $A$, so her largest outside
good is worth at most $1/K$. Consequently,
\[
F_A\le\frac{3}{K}<\frac{c}{n}.
\]

Since $T_A=1$, this contradicts $c$-consistency. Hence $B$ must miss an entire round.

Let $V$ be $B$'s total at the start of the round she misses. Append one good worth $1-S_A$ to $A$,
zero to $B$, and one to every other agent. Agent $B$ entered the round with total value $V$,
missed $L$ goods worth $V$ each, and values the final good at zero. Thus $T_B=(L+1)V$. Her own
value is at most $V$, and her largest outside good is worth exactly $V$, since all goods preceding
the round have combined value $V$. It follows that
\begin{equation}
\frac{nF_B}{T_B}\le\frac{2n}{L+1}.
\label{eq:missed-round}
\end{equation}

Every other agent has total value one, and $2^{-P}\le T_B<1$, so the two-sided prediction error is
at most $2^P$. Since the algorithm is deterministic, its decisions specify a fixed finite input.

For the smoothness bound, take any sufficiently large $E$ and choose $L+1=\lfloor\log_K(\log_2
E)\rfloor$. Then $P=K^{L+1}\le\log_2 E$, so the prediction error is at most $E$. Since
$L+1=\Theta_{n,c}(\ln\ln E)$,~\eqref{eq:missed-round} gives $O_{n,c}(1/\ln\ln E)$.

For the robustness bound, take any sufficiently large $m$ and choose
$L+1=\lfloor\log_K(m-2)\rfloor$. The input contains one initial good, fewer than $P$ goods in the
rounds, and one final good. Since $P+2\le m$, we can append zero-valued goods to obtain exactly
$m$ goods without changing~\eqref{eq:missed-round}. Now $L+1=\Theta_{n,c}(\ln m)$,
so~\eqref{eq:missed-round} gives $O_{n,c}(1/\ln m)$. Finally, choosing
$\varepsilon=\min\{\frac12,1-c\}$ in Theorem~\ref{prop:upper} gives consistency at least $c$ and
matches the upper bounds on smoothness and robustness for fixed $n$ and $c$.
\end{proof}

Theorem~\ref{prop:matching} uses a single accurate completion to show that $B$ must miss an entire
round. Under exact consistency, we consider how the input could be completed after each
allocation. By spreading the remaining predicted value over many small goods, we can limit the
increase in each agent's largest outside value. In the next construction, the resulting constraint
on $A$'s allocation forces $B$ to miss a large fraction of each round's value to her.

\begin{theorem}\label{prop:exact-lower}
Fix $n\ge2$. For every deterministic $1$-consistent online algorithm with total-value predictions,
the following upper bounds hold.

\begin{enumerate}
\item \textbf{Smoothness.} With two-sided prediction error at most $E$, the worst-case PROP1
factor over finite inputs is $O_n(1/(\ln E)^{1/(n+1)})$.
\item \textbf{Robustness.} With arbitrary predictions, the worst-case PROP1 factor on $m$ goods is
$O_n(1/m^{1/(n+1)})$.
\end{enumerate}
\end{theorem}

\begin{proof}
Fix a deterministic $1$-consistent algorithm. For each integer $k\ge2$, we construct an input on
which an agent $B$ satisfies $nF_B/T_B\le n/k$. Each round begins with up to $n$ goods of
geometrically increasing value to $B$. If she receives all $n$, exact consistency forces the
algorithm to give the next $k$ goods to another agent $A$.

Choose positive predictions and measure each agent's values in units of her predicted total. Let
$R=k^n$ be the number of rounds, put $b=n^2$, and set $a_j=b^{(k+1)j}$ for $j=1,\ldots,R$. Each
round contains at most $n+k$ goods. Write $Q=R(n+k)$ and choose
\[
P=4n^2\bigl(1+Q\max\{a_R,k^{n-1}\}\bigr).
\]

A pair gives the values of a good to $A$ and $B$, respectively. Every other agent values all goods
in these rounds at zero.

In round $j$, offer up to $n$ goods in order, with values
\[
\left(\frac{a_j}{P},\frac{k^\ell}{P^2}\right),
\qquad \ell=0,\ldots,n-1.
\]

End the round at the first good in this list that $B$ misses. If $B$ receives all $n$, offer $k$
additional goods in order, with values
\[
\left(\frac{d_{j,h}}{P},\frac{k^{n-1}}{P^2}\right),
\qquad
d_{j,h}=b^{(k+1)(j-1)+h},
\qquad h=1,\ldots,k,
\]
and then end the round.

\emph{Exact consistency after each allocation.} Consider the state immediately after any good has
been allocated during the $R$ rounds. Let $S_i$ be agent $i$'s total value for all goods allocated
so far, $X_i$ the value she has received, and $B_i$ her largest value for any of these goods
assigned to another agent. Set $B_i=0$ if there is no such good. By the choice of $P$,
\[
S_A\le\frac{Qa_R}{P}<\frac{1}{4n^2},
\qquad
S_B\le\frac{Qk^{n-1}}{P^2}<\frac{1}{4n^2P}.
\]

In particular, $S_i<1$ for every agent. Write $Z_i=n(X_i+B_i)-S_i$.

For any integer $H\ge1$, consider the input that agrees with the construction through this
allocation and ends with $H$ identical goods, each worth $(1-S_i)/H$ to agent $i$. Every agent
then has total value one. If $i$ receives $h_i$ of the final $H$ goods, her final own value is
$X_i+h_i(1-S_i)/H$. Every outside good from the rounds is worth at most $B_i$ to her, and every
outside good from the completion is worth $(1-S_i)/H$. Exact consistency therefore gives
\[
\begin{aligned}
\frac{1}{n}
&\le F_i\\
&\le X_i+h_i\frac{1-S_i}{H}
   +\max\left\{B_i,\frac{1-S_i}{H}\right\}\\
&\le X_i+B_i+(h_i+1)\frac{1-S_i}{H}.
\end{aligned}
\]

Rearranging, summing over the agents, and using $\sum_i h_i=H$, we obtain
\[
\sum_i\frac{1/n-X_i-B_i}{1-S_i}
\le \sum_i\frac{h_i+1}{H}
=1+\frac{n}{H}.
\]

The allocation made before the completion begins is the same for every $H$, so the left-hand side
is independent of $H$. Letting $H$ tend to infinity bounds it by one. Since
\[
\frac{1/n-X_i-B_i}{1-S_i}
=\frac{1}{n}-\frac{Z_i}{n(1-S_i)},
\]
we obtain $\sum_i Z_i/(1-S_i)\ge0$. Every agent other than $A$ and $B$ has $Z_i=0$ during the rounds, so
\begin{equation}
\frac{Z_A}{1-S_A}+\frac{Z_B}{1-S_B}\ge0.
\label{eq:completion}
\end{equation}

Every value of $A$ during the rounds is a multiple of $1/P$, so $Z_A$ is also a multiple of $1/P$.
If $Z_A<0$, then $Z_A\le-1/P$ and hence $Z_A/(1-S_A)\le-1/P$. For agent $B$, her own bundle and
any one outside good together have value at most $S_B$, giving $X_B+B_B\le S_B$. Thus
\[
\frac{Z_B}{1-S_B}
\le\frac{(n-1)S_B}{1-S_B}
\le 2(n-1)S_B
<\frac{n-1}{2n^2P}
<\frac{1}{P}.
\]

These two bounds would make the left-hand side of~\eqref{eq:completion} negative. We conclude that
$Z_A\ge0$ after every allocation during the rounds. By the definition of $Z_A$, this gives
\begin{equation}
n(X_A+B_A)\ge S_A.
\label{eq:forced-prefix}
\end{equation}

\emph{Allocation of the additional goods.} Suppose $B$ receives all $n$ initial goods in round
$j$. Consider its $h$-th additional good and write $d=d_{j,h}=b^r$, where $r=(k+1)(j-1)+h$. This
good is worth $d/P<a_j/P$ to $A$.

Let $Y$ be $A$'s total value for all preceding goods other than the $n$ initial goods of this
round. Each value contributing to $Y$ has the form $b^s/P$ with $s<r$. Each exponent occurs at
most $n$ times, since the initial goods of a round share one exponent and each additional good has
its own exponent. Hence
\[
Y\le\frac{n}{P}\sum_{s=0}^{r-1}b^s
<\frac{nd}{P(b-1)}.
\]

Suppose the current good goes to someone other than $A$. Then $X_A\le Y$. Her largest outside
value is exactly $a_j/P$, because $B$ received all $n$ initial goods and every other good
allocated so far is worth less to $A$. Since $S_A=Y+na_j/P+d/P$ after this allocation, we have
\[
\begin{aligned}
Z_A
&\le n\left(Y+\frac{a_j}{P}\right)
     -\left(Y+\frac{na_j}{P}+\frac{d}{P}\right)\\
&=(n-1)Y-\frac{d}{P}\\
&<\left(\frac{n(n-1)}{b-1}-1\right)\frac{d}{P}
=-\frac{d}{(n+1)P}<0,
\end{aligned}
\]
where the last equality uses $b=n^2$. This contradicts~\eqref{eq:forced-prefix}. Therefore $A$
receives every additional good in this round.

\emph{Agent $B$'s final guarantee.} In any round, let $\ell\in\{0,\ldots,n\}$ be the number of
initial goods that $B$ receives. Their combined value to her is $\sum_{s=0}^{\ell-1}k^s/P^2$. If
$\ell<n$, the round ends when she misses the next good, worth $k^\ell/P^2$. If $\ell=n$, she
misses all $k$ additional goods, whose combined value is $k\cdot k^{n-1}/P^2=k^\ell/P^2$. In
either case, the value she misses in the round is
\[
\frac{k^\ell}{P^2}
=(k-1)\sum_{s=0}^{\ell-1}\frac{k^s}{P^2}+\frac{1}{P^2}.
\]

Thus each round increases $S_B-kX_B$ by exactly $1/P^2$. After all $R$ rounds,
\[
S_B=kX_B+\frac{R}{P^2}.
\]

Every good in the rounds is worth at most $k^{n-1}/P^2=R/(kP^2)$ to $B$. Consequently,
\[
X_B+B_B
\le X_B+\frac{R}{kP^2}
=\frac{S_B}{k}.
\]

Finish with one good worth zero to $B$ and $1/P^2$ to every other agent. Agent $B$ has $T_B=S_B\ge
R/P^2$, and every other agent has total value at least $1/P^2$. The bounds on the values seen
during the rounds give $T_i\le1$ for every agent. The two-sided prediction error is therefore at
most $P^2$, and
\begin{equation}
\frac{nF_B}{T_B}
=\frac{n(X_B+B_B)}{S_B}
\le\frac{n}{k}.
\label{eq:exact-bound}
\end{equation}

\emph{Smoothness.} We have $\ln Q=n\ln k+\ln(n+k)$ and $\ln a_R=(k+1)k^n\ln b$. By the definition
of $P$, there is a constant $C_n>0$, depending only on $n$, such that $\ln(P^2)\le C_n k^{n+1}$
for every $k\ge2$. For any sufficiently large $E$, take
\[
k=\left\lfloor\left(\frac{\ln E}{C_n}\right)^{1/(n+1)}\right\rfloor.
\]

Then $P^2\le E$, so the constructed input has prediction error at most $E$. Since $k=\Theta_n((\ln
E)^{1/(n+1)})$, equation~\eqref{eq:exact-bound} gives the upper bound $O_n(1/(\ln E)^{1/(n+1)})$.

\emph{Robustness.} The input yielding~\eqref{eq:exact-bound} consists of the $R$ rounds and one
final good. Its length is at most
\[
Q+1=k^n(n+k)+1\le(n+1)k^{n+1}+1.
\]

For any sufficiently large $m$, take
\[
k=\left\lfloor\left(\frac{m-1}{n+1}\right)^{1/(n+1)}\right\rfloor.
\]

Then $Q+1\le m$. Append goods worth zero to every agent until the input has exactly $m$ goods.
This preserves $F_B$ and $T_B$, so~\eqref{eq:exact-bound} continues to hold. Since
$k=\Theta_n(m^{1/(n+1)})$, the worst-case PROP1 factor on $m$ goods is $O_n(1/m^{1/(n+1)})$.
\end{proof}

For fixed $n$, the smoothness upper bound is $o(1/\ln\ln E)$ and the robustness upper bound is
$o(1/\ln m)$. Thus exact consistency rules out the smoothness and robustness guarantees of
Theorem~\ref{prop:upper}.

\section{Fair Division with Item-Value Predictions}\label{sec:mms}

We now consider item-value predictions. For PROP1, we can simply set $\widehat T_i=p_i(M)$ for
each agent $i$ and apply the algorithm of Section~\ref{sec:prop}. Since the resulting total-value
predictions have error at most $E$, all three guarantees carry over. In particular, for fixed $n$
and any fixed consistency requirement $0<c<1$, we obtain $\Omega(1/\ln\ln E)$-smoothness.

For stronger fairness notions, even accurate predictions of aggregate information may be
insufficient. With exact total values, no online algorithm can guarantee a positive approximation
to MMS or EF1 for $n\ge3$~\cite{zbw,npt}. Knowing each agent's maximum item value also
fails to yield any positive approximation to MMS or EF1~\cite{choo}. Predicting each agent's MMS
directly has a similar limitation. Even when all predictions are upper estimates, any
deterministic online algorithm without an error bound has worst-case MMS factor zero at some
finite error level~\cite{cz}.

If a valid error bound $E$ is known in advance, item-value predictions yield an interval of
multiplicative width $E^2$ for the MMS of each agent with positive predicted MMS. Applying the
interval algorithm of Chen and Zhu~\cite{cz} gives an $\Omega(1/(nE))$-MMS guarantee.

Without knowing $E$, a natural approach is to compute an allocation on the predicted instance
before the first arrival and assign each arriving good to its designated recipient. The
following proposition establishes the worst-case dependence on prediction error for algorithms
that fix the allocation in advance. A similar quadratic loss for MMS was observed by Kulkarni
et al.~\cite{kms} in a model with sequentially arriving agents.

\begin{proposition}\label{base:transfer}
Let $\mathcal F\in\{\mathrm{MMS},\mathrm{TPS},\mathrm{EF1},\mathrm{EFX}\}$. Any allocation that
achieves $\alpha$-$\mathcal F$ on the predicted instance achieves $\alpha/E^2$-$\mathcal F$ on the
actual instance. Moreover, for every $n\ge2$ and $E\ge1$, any deterministic algorithm that fixes
the entire allocation before the first arrival has an instance with prediction error $E$ on which
its approximation factor is at most $1/E^2$ for all four fairness notions.
\end{proposition}

\begin{proof}
Let $A$ be the allocation computed on the predicted instance.

For MMS and TPS, write $s_i(p)$ and $s_i(v)$ for agent $i$'s predicted and actual shares,
respectively. Both shares are monotone in the item values and homogeneous of degree one. Thus
$s_i(v)\le E s_i(p)$, and
\[
v_i(A_i)
\ge\frac{p_i(A_i)}{E}
\ge\frac{\alpha s_i(p)}{E}
\ge\frac{\alpha s_i(v)}{E^2}.
\]

For EF1 and EFX, whenever $p_i(A_i)\ge\alpha p_i(A_j\setminus\{g\})$, we have
\[
\begin{aligned}
v_i(A_i)
&\ge\frac{p_i(A_i)}{E}\\
&\ge\frac{\alpha}{E}p_i(A_j\setminus\{g\})\\
&\ge\frac{\alpha}{E^2}v_i(A_j\setminus\{g\}).
\end{aligned}
\]

For EF1, we can remove the same good as in the predicted instance. For EFX, finite prediction
error ensures that $p_i(g)>0$ if and only if $v_i(g)>0$.

For the upper bound, suppose all agents predict value one for each of $n+1$ goods. Fix any
allocation $A$ determined before the first arrival. Some agent $i$ receives at most one good. Let
every agent value each good in $A_i$ at $1/E$ and every other good at $E$.

Agent $i$ receives value at most $1/E$. Since at least $n$ goods have value $E$, both her MMS and
her TPS are at least $E$. Moreover, some other agent receives at least two of these goods, leaving
value at least $E$ to agent $i$ after the removal of any one good. Thus the approximation factor
is at most $1/E^2$ for all four fairness notions.
\end{proof}

\textbf{For which fairness notions can an online algorithm improve upon the quadratic
dependence on $E$ without knowing the error bound?}

For fixed $n$, we achieve optimal smoothness of $\Theta(1/E)$ together with constant consistency
for TPS and MMS. The same asymptotic guarantees hold for EF1 when $n=2$. For all three notions,
no positive robustness guarantee is possible for any fixed $m>n$. We also examine the extent
to which our results for TPS and MMS extend to frequency predictions. For EFX, the quadratic
dependence on $E$ is unavoidable even for two agents.

\subsection{An algorithm with constant consistency}\label{sec:item-algorithm}

\enlargethispage*{\baselineskip}
We establish our guarantees for TPS, which dominates MMS and admits a useful characterization
in terms of deleting goods. This characterization plays a central role in the analysis of both
phases of our algorithm.

\begin{theorem}\label{mms:adaptive}
Let $L=\max\{n,8/3\}$. There is a deterministic online algorithm with item-value predictions that
achieves the following guarantees simultaneously without knowing the prediction error.

\begin{enumerate}
\item \textbf{Consistency.} With accurate predictions, the algorithm achieves
$\frac{L}{3n-2}$-TPS. This factor exceeds $1/3$ for every $n$ and equals the optimal factor $2/3$
for two agents.
\item \textbf{Smoothness.} For every $E\ge1$, the algorithm achieves $\frac{1}{(3n-2)E}$-TPS on
inputs of prediction error at most $E$. For $1\le E\le2$, the guarantee improves to
$\frac{L}{(3n-2)E^2}$-TPS.
\end{enumerate}
\end{theorem}

\noindent
\textbf{Normalization.} For each agent $i$ with positive predicted TPS, we scale her predictions so that
$\mathrm{TPS}_n(p_i)=3n-2$ and apply the same scale factor to each actual value upon arrival. We
continue to use $p_i$ and $v_i$ for the resulting valuations. Agents with zero predicted TPS are
initially inactive, and their predictions and actual values remain unchanged. After normalization,
receiving actual value at least $1$ suffices for the general smoothness guarantee, since
\[
\mathrm{TPS}_n(v_i)
\le E\,\mathrm{TPS}_n(p_i)
=E(3n-2)
\]
for every initially active agent $i$.

\medskip\noindent
\textbf{Algorithmic idea.} \looseness=-1 Consider an instance with accurate predictions. Before normalization,
every agent values each of the first $n$ goods at $1$ and each
of the last $n-1$ goods at $n$. The total value is $n^2$, and grouping the small goods together
and placing each large good in a separate bundle gives $n$ bundles worth $n$ each. Thus both TPS
and MMS equal $n$. If the first $n$ goods go to distinct agents, some agent receives no large good
and ends up with only $1/n$ of her TPS. To achieve constant consistency, the algorithm must allow
some agent to accumulate a constant fraction of the small goods.

Our algorithm consists of two phases. Phase 1 aims to achieve constant consistency and provides a
stronger smoothness guarantee when the prediction error is at most $2$. Phase 2 ensures the
general smoothness guarantee for larger prediction errors.

\medskip\noindent
\textbf{Phase 1.} To achieve constant consistency, we aim to give every initially active agent
actual value at least $L$ under accurate predictions, yielding a consistency factor of
$L/(3n-2)>1/3$. The main idea is to let some agents accumulate small goods while others wait for
large goods. We call a good $g$ \emph{large} for agent $i$ if $p_i(g)\ge L$. By the preceding
bound on $\mathrm{TPS}_n(v_i)$, an agent who has accumulated actual value at least $1$ from small
goods has already secured the general smoothness guarantee. We allow her to continue accumulating
small goods toward the higher target $L$, provided that the other agents have sufficiently many
large goods remaining.

In the example above, after normalization, the first small good gives its recipient\hspace*{0pt plus .7em}\linebreak
value $(3n-2)/n>1$. Each of the other $n-1$ agents still has $n-1$ large goods
remaining. They can therefore wait while the first recipient continues accumulating small goods
until her score reaches $L$.

\medskip\noindent
\textbf{Phase 2.} If an arriving good reveals a prediction error greater than $2$, the algorithm
enters Phase 2 before assigning that good. It now focuses on agents whose received bundles have
actual value below $1$.

Even when predictions are inaccurate, they remain useful for identifying valuable opportunities.
In particular, a good with predicted value at least $L$ still has actual value at least $L/E$.
This is especially important for agents who have passed up small goods in anticipation of
receiving large goods.

However, repeatedly relying on overestimated values may allow an agent to receive many goods of
little actual value. We therefore limit how long an agent can benefit from her predictions. At the
beginning of Phase 2, we reset each remaining agent's score to the actual value of her received
bundle. An agent waiting for large goods can still receive a small good in this phase, but only
its actual value counts toward her score. Once an agent's score reaches $1$, we use only her
actual values to determine subsequent score increments. She remains active until the actual value
of her received bundle reaches $1$.

\begin{algorithm}[H]
\caption{Online allocation with item-value predictions}
\label{alg:item-values}
\fontsize{9.5}{10.7}\selectfont
\begin{algorithmic}[1]
\Statex \textbf{Initialization}
\State $L\gets\max\{n,8/3\}$
\State $A_i\gets\varnothing$, $W_i\gets 0$, and $t_i\gets 0$ for every $i\in N$
\State $I\gets\{i\in N:\mathrm{TPS}_n(p_i)>0\}$
\ForAll{$i\in I$}
    \State $r_i\gets|\{g\in M:p_i(g)\ge L\}|$
\EndFor

\Statex \textbf{Phase 1}
\For{each good $g$ arriving at time $t=1,\ldots,m$}
    \State $U\gets\{i\in I:v_i(A_i)<1\}$\phantomsection\label{ln:unserved}
    \If{$\operatorname{err}(p_i(g),v_i(g))>2$ for some $i\in N$}
        \State $I\gets U$ and $W_i\gets v_i(A_i)$ for each $i\in U$\phantomsection\label{ln:reset}
        \State Go to Phase 2, starting with $g$
    \EndIf
    \State $C\gets I$\phantomsection\label{ln:candidates}
    \ForAll{$i\in I$}
        \State $\Delta_i\gets\max\{p_i(g),v_i(g)\}$
        \If{$i\in U$, $\max_{h\in N}t_h>0$, $r_i\ge |U|$, and $\Delta_i<L$}\phantomsection\label{ln:wait-condition}
            \State $C\gets C\setminus\{i\}$\phantomsection\label{ln:exclude-waiting} \Comment{A waiting agent skips $g$}
        \EndIf
    \EndFor
    \If{$C=\varnothing$}
        \State Choose $j\in N\setminus I$ and set $\Delta_j\gets 0$
    \ElsIf{$\Delta_i\ge L$ for some $i\in C$}\phantomsection\label{ln:large-condition}
        \State Choose $j\in\operatorname*{arg\,min}_{i\in C:\,\Delta_i\ge L}t_i$\phantomsection\label{ln:min-timestamp}
    \Else
        \State Choose $j\in\operatorname*{arg\,max}_{i\in C}\Delta_i$\phantomsection\label{ln:max-increment}
    \EndIf
    \State $A_j\gets A_j\cup\{g\}$, $W_j\gets W_j+\Delta_j$\phantomsection\label{ln:award-first}
    \If{$j\in U$, $\Delta_j<L$, and $v_j(A_j)\ge 1$}\phantomsection\label{ln:timestamp-condition}
        \State $t_j\gets t$\phantomsection\label{ln:timestamp-first}
    \EndIf
    \If{$W_j\ge L$}\phantomsection\label{ln:first-exit}
        \State $I\gets I\setminus\{j\}$\phantomsection\label{ln:remove-first}
    \EndIf
    \State Decrease $r_i$ by $1$ for each $i\in I$ with $p_i(g)\ge L$
\EndFor

\algstore{itemvalues}
\end{algorithmic}
\end{algorithm}

\begin{algorithm}[H]
\ContinuedFloat
\caption[]{Online allocation with item-value predictions \textit{(continued)}}
\fontsize{9.5}{10.7}\selectfont
\begin{algorithmic}[1]
\algrestore{itemvalues}
\Statex \textbf{Phase 2}
\For{each remaining good $g$ arriving at time $t$}
    \State $U\gets\{i\in I:W_i<1\}$
    \ForAll{$i\in I\setminus U$}\phantomsection\label{ln:scored}
        \State $\Delta_i\gets v_i(g)$
    \EndFor\phantomsection\label{ln:end-scored}
    \ForAll{$i\in U$}\phantomsection\label{ln:unscored}
        \If{$\max_{h\in N}t_h>0$, $r_i\ge |U|$, and $p_i(g)<L$}\phantomsection\label{ln:wait-second}
            \State $\Delta_i\gets v_i(g)$\phantomsection\label{ln:waiting-value} \Comment{A waiting agent competes using her actual value}
        \Else
            \State $\Delta_i\gets\max\{p_i(g),v_i(g)\}$
        \EndIf\phantomsection\label{ln:end-wait}
    \EndFor
    \If{$I=\varnothing$}
        \State Choose $j\in N$ and set $\Delta_j\gets 0$
    \ElsIf{$v_i(g)\ge 1$ for some $i\in U$}\phantomsection\label{ln:priority-actual}
        \State Choose $j\in\{i\in U:v_i(g)\ge 1\}$\phantomsection\label{ln:choose-actual}
    \ElsIf{$\Delta_i\ge 1$ for some $i\in I$}\phantomsection\label{ln:priority-score}
        \State Choose $j\in\operatorname*{arg\,min}_{i\in I:\,\Delta_i\ge 1}t_i$\phantomsection\label{ln:min-time-second}
    \Else
        \State Choose $j\in\operatorname*{arg\,max}_{i\in I}\Delta_i$\phantomsection\label{ln:max-second}
    \EndIf
    \State $A_j\gets A_j\cup\{g\}$, $W_j\gets W_j+\Delta_j$\phantomsection\label{ln:award-second}
    \If{$v_j(A_j)\ge 1$}\phantomsection\label{ln:second-exit}
        \State $I\gets I\setminus\{j\}$\phantomsection\label{ln:remove-second}
    \ElsIf{$j\in U$ and $W_j\ge 1$}
        \State $t_j\gets t$\phantomsection\label{ln:timestamp-second}
    \EndIf
    \State Decrease $r_i$ by $1$ for each $i\in I$ with $p_i(g)\ge L$
\EndFor
\State \Return $(A_1,\ldots,A_n)$
\end{algorithmic}
\end{algorithm}

\medskip\noindent
\textbf{Timestamps.} Each agent $i$ has a timestamp $t_i$, initially $0$. When
Algorithm~\ref{alg:item-values} assigns a positive timestamp to $i$ (line~\ref{ln:timestamp-first}
or~\ref{ln:timestamp-second}), it records the arrival index of the current good in the full
sequence. Once positive, $t_i$ remains unchanged even after $i$ leaves $I$.

In both phases, immediately before each assignment, we have
\[
U=\{i\in I:t_i=0\}.
\]

Indeed, in Phase 1, an agent who reaches actual value $1$ either receives a positive timestamp or
leaves $I$. At the phase switch, only agents in $U$ remain active, and their scores are reset to
their accumulated actual values, which are below $1$. In Phase 2, an agent whose score reaches $1$
either receives a positive timestamp or leaves $I$. Thus minimizing $t_i$ gives priority to agents
in $U$, followed by the remaining active agents in the order in which they received their
timestamps.

The choice of recipient is always well defined. It suffices to show that $N\setminus
I\ne\varnothing$ whenever $C=\varnothing$ in Phase 1. Suppose $C=\varnothing$ and
$I\ne\varnothing$. Since $C$ is initially equal to $I$, at least one agent has been removed from
$C$, which requires $t_h>0$ for some $h\in N$. If $h$ were still active, she would not belong to
$U$ and hence could not have been removed from $C$, contradicting $C=\varnothing$. Therefore,
$h\in N\setminus I$.

\medskip\noindent
\textbf{An equivalent expression for TPS.} For a nonnegative additive valuation $q$ and any $x\ge0$, we have
\[
\sum_{g\in M}\min\{q(g),x\}
=
\min_{D\subseteq M}
\bigl(q(M\setminus D)+|D|x\bigr).
\]

Indeed, each good $g$ contributes $x$ if it belongs to $D$ and $q(g)$ otherwise. The minimum is at
least $nx$ precisely when
\[
q(M\setminus D)\ge(n-|D|)x
\]
for every $D\subseteq M$ with $|D|<n$. Taking the largest feasible $x$ gives
\begin{equation}
\mathrm{TPS}_n(q)
=
\min_{\substack{D\subseteq M\\|D|<n}}
\frac{q(M\setminus D)}{n-|D|}.
\label{eq:tps-deletion}
\end{equation}

In the analysis, $U$ always denotes the set of active agents with timestamp zero in the current
state, including immediately after an assignment.

\medskip\noindent
\textbf{Waiting property.} As indicated in lines~\ref{ln:wait-condition}--\ref{ln:exclude-waiting}
and~\ref{ln:wait-second}--\ref{ln:waiting-value} of Algorithm~\ref{alg:item-values}, we say that
an agent $i\in U$ \emph{waits} if $\max_{h\in N}t_h>0$ and $r_i\ge |U|$. Once an agent starts
waiting, she continues to wait until she leaves $U$.

To see this, observe that $U$ can only shrink. At the phase switch, each retained agent's score is
reset to her accumulated actual value, which is below $1$, so the switch leaves $U$ unchanged. Fix
an agent $i\in U$. Whenever a large good for $i$ arrives, we have $p_i(g)\ge L$ and hence
$\Delta_i\ge L$. We show that its recipient $j$ leaves $U$ in either phase.

\begin{itemize}
\item In Phase 1, agent $i$ remains in $C$ since $\Delta_i\ge L$. As $t_i=0$, the algorithm
selects a recipient $j$ with $t_j=0$ and $\Delta_j\ge L$. Thus $j\in U$, and her score reaches
$L$, causing her to leave $I$.
\item In Phase 2, if some agent in $U$ has actual value at least $1$ for $g$, the algorithm
selects such an agent, who immediately leaves $I$. Otherwise, since $t_i=0$ and $\Delta_i\ge 1$,
the algorithm selects a recipient $j$ with $t_j=0$ and $\Delta_j\ge 1$. Thus $j\in U$, and her
score reaches $1$, so she either leaves $I$ or receives a positive timestamp.
\end{itemize}

In either case, whenever $r_i$ decreases by $1$, $|U|$ also decreases by at least $1$. It follows
that $r_i-|U|$ cannot decrease while $i$ remains in $U$. Since a positive timestamp is never
removed, the waiting condition continues to hold.

At the end of the input, no agent is still waiting, since $r_i=0<|U|$ for every agent $i$
remaining in $U$. Consequently, every agent who has ever waited must have left $U$ by the end of
the input.

Under finite prediction error, an agent with zero predicted TPS also has zero actual TPS. We
therefore consider only initially active agents. Write $\Delta_j(g)$ for the score increment
computed for agent $j$ when good $g$ arrives. Every good assigned in Phase 1 has prediction error
at most $\min\{E,2\}$. Summing the inequalities $v_j(g)\le\Delta_j(g)\le\min\{E,2\}v_j(g)$ over
the goods received by $j$ while active gives
\begin{equation}
v_j(A_j)\le W_j\le\min\{E,2\}v_j(A_j)
\label{eq:increments}
\end{equation}
throughout Phase 1, up to and including the assignment on which $j$ leaves $I$, if any.

\begin{lemma}\label{mms:phase-one}
If the prediction error is at most $E$ with $1\le E\le2$, Algorithm~\ref{alg:item-values} achieves
$\frac{L}{(3n-2)E^2}$-TPS.
\end{lemma}

\begin{proof}
All goods are assigned in Phase 1. Whenever an agent $j$ leaves $I$, her score satisfies $W_j\ge
L$. By~\eqref{eq:increments}, she has received actual value at least $L/E$, which suffices for the
claimed guarantee since $\mathrm{TPS}_n(v_j)\le E(3n-2)$.

Fix an agent $i$ who remains active at the end of the input. We first show that $i$ never waited.
Suppose otherwise. By the waiting property, she must have eventually left $U$. However, while
waiting, she is removed from $C$ whenever $\Delta_i(g)<L$. Thus she can receive a good only if
$\Delta_i(g)\ge L$, in which case her score reaches $L$ and she immediately leaves $I$, a
contradiction.

Since $i$ remained active throughout Phase 1 and only waiting agents can be removed from $C$
(Algorithm~\ref{alg:item-values}, lines~\ref{ln:candidates}--\ref{ln:exclude-waiting}), she
belonged to $C$ at every step. In particular, $C$ was never empty, so no inactive agent received a
good. Moreover, whenever a good $g$ was assigned to an agent $j$ with $\Delta_j(g)<L$, the
algorithm maximized the score increment over $C$ (line~\ref{ln:max-increment}), giving
\[
\max\{p_i(g),v_i(g)\}
=\Delta_i(g)\le\Delta_j(g).
\]

For every large good $g$ for $i$, we have $\Delta_i(g)\ge L$. Its recipient therefore also had a
score increment of at least $L$ and immediately left $I$. Hence all large goods for $i$ were
assigned to distinct opponents.

Let $D$ be the set of large goods for $i$, and write $|D|=n-d$, where $1\le d\le n$. Among the
recipients of goods in $D$, let $a$ be the number who already had a positive timestamp immediately
before receiving their respective goods. By definition, $0\le a\le n-d$.

\begin{claim}\label{clm:large-recipients}
We have \(a\le d-1\).
\end{claim}

\begin{proof}[Proof of Claim~\ref{clm:large-recipients}]
The claim is immediate if \(a=0\). Suppose \(a>0\). Whenever an agent \(j\) with a positive
timestamp received a good \(g\in D\), agent \(i\) also belonged to \(C\) and satisfied
\(\Delta_i(g)\ge L\). Since the algorithm minimizes the timestamp among such candidates
(lines~\ref{ln:large-condition}--\ref{ln:min-timestamp}), we must have
\[
0<t_j<t_i.
\]

The inequality is strict because at most one agent receives a positive timestamp at each step.
Thus all \(a\) agents received their timestamps before \(i\) received hers.

Suppose \(s\) goods in \(D\) arrived before time \(t_i\), the time at which \(i\) received her
positive timestamp. Since \(i\) still had timestamp \(0\) when each of these goods arrived, its
recipient also had timestamp \(0\) and immediately left \(I\). These \(s\) recipients are
therefore distinct from the \(a\) agents with earlier positive timestamps. Immediately before the
assignment at time \(t_i\), none of these \(s+a\) agents belongs to \(U\), so \(|U|\le n-s-a\).

At this point, \(i\in U\), and at least one agent already had a positive timestamp. Since \(i\)
was not waiting, we must have \(r_i<|U|\). It follows that
\[
n-d-s=r_i<|U|\le n-s-a,
\]
which gives \(a<d\), proving the claim.
\end{proof}

We now delete the $n-d$ goods in $D$. By~\eqref{eq:tps-deletion} and the normalization
$\mathrm{TPS}_n(p_i)=3n-2$, we have
\[
p_i(M\setminus D)\ge d(3n-2).
\]

To derive an upper bound on the remaining predicted value $p_i(M\setminus D)$, we partition the
agents into four groups. Table~\ref{tab:large-recipients} summarizes their contributions, with
each recipient's timestamp evaluated immediately before receiving her good in $D$.

\begin{table}[htbp]
\centering\small
\caption{Upper bounds on the predicted value of each remaining bundle to agent $i$.}\label{tab:large-recipients}
\renewcommand{\arraystretch}{1.25}
\begin{tabular}{@{}lcc@{}}
\toprule
\textbf{Group} & \textbf{Number of agents} & $p_i(A_j\setminus D)$ \\
\midrule
Agent $i$ & $1$ & $\le W_i$ \\
Recipients of goods in $D$ with timestamp $0$ & $n-d-a$ & $<E\le2$ \\
Recipients of goods in $D$ with a positive timestamp & $a$ & $<L$ \\
Remaining opponents & $d-1$ & $<2L$ \\
\bottomrule
\end{tabular}
\end{table}

Agent $i$'s own bundle contributes at most $W_i$, since every score increment is at least the
corresponding predicted value.

Consider a recipient $j$ of a good $g\in D$. Since $j$ remained active until receiving $g$, all
her earlier score increments were below $L$. As $i$ belonged to $C$ at every step, each earlier
good $f$ received by $j$ satisfies
\[
\max\{p_i(f),v_i(f)\}
=\Delta_i(f)\le\Delta_j(f).
\]

Moreover, $j$ received no further goods after receiving $g$. If she had timestamp $0$ immediately
before receiving $g$, then $j\in U$ at that point and hence $v_j(A_j\setminus\{g\})<1$.
Applying~\eqref{eq:increments} immediately before this assignment gives
\[
\begin{aligned}
\max\bigl\{
p_i(A_j\setminus\{g\}),
v_i(A_j\setminus\{g\})
\bigr\}
&\le
\sum_{f\in A_j\setminus\{g\}}\Delta_j(f)\\
&\le E v_j(A_j\setminus\{g\})\\
&<E\le2.
\end{aligned}
\]

If $j$ already had a positive timestamp, her score immediately before receiving $g$ was below $L$,
so $p_i(A_j\setminus\{g\})<L$.

Finally, consider any of the remaining $d-1$ opponents. If she received any goods, her score
before her last assignment was below $L$. As $i$ always belonged to $C$, the predicted value to
$i$ of all her earlier goods was also below $L$. Her last good had predicted value below $L$ to
$i$, since it was not in $D$. Thus her bundle contributes less than $2L$.

Combining these bounds gives
\begin{equation}
\begin{aligned}
d(3n-2)
&\le p_i(M\setminus D)\\
&\le W_i+2(n-d-a)+La+2L(d-1)\\
&=W_i+2(n-d)+(L-2)a+2L(d-1).
\end{aligned}
\label{eq:phase-one-bundles}
\end{equation}

For $n\ge3$, substituting $L=n$ and applying Claim~\ref{clm:large-recipients}
to~\eqref{eq:phase-one-bundles} yields
\[
\begin{aligned}
d(3n-2)
&\le W_i+2(n-d)+(n-2)(d-1)+2n(d-1)\\
&=W_i+2(n-d)+(3n-2)(d-1).
\end{aligned}
\]

Rearranging gives
\[
W_i\ge n+2(d-1)\ge L,
\]
contradicting that $i$ remains active.

For $n=2$, we have $L=8/3$. By Claim~\ref{clm:large-recipients} and $a\le n-d$, we obtain
$a\le\min\{d-1,2-d\}=0$. If $d=2$, then~\eqref{eq:phase-one-bundles} gives $W_i\ge8-2L=L$, again a
contradiction. Hence $d=1$, and~\eqref{eq:phase-one-bundles} gives $W_i\ge2$.
By~\eqref{eq:increments}, we have $v_i(A_i)\ge2/E$. Let $g$ be the unique large good for $i$.
Since $a=0$, the other agent $j$ had timestamp $0$ immediately before receiving $g$. As
established above for such recipients, $v_i(A_j\setminus\{g\})<E$. Deleting $g$
in~\eqref{eq:tps-deletion} gives
\[
\begin{aligned}
\mathrm{TPS}_2(v_i)
&\le v_i(A_i)+v_i(A_j\setminus\{g\})\\
&<v_i(A_i)+E\\
&\le\left(1+\frac{E^2}{2}\right)v_i(A_i)\\
&\le\frac{3E^2}{2}v_i(A_i).
\end{aligned}
\]

Thus agent $i$ receives at least $\frac{2}{3E^2}=\frac{L}{(3n-2)E^2}$ of her TPS, completing the proof.
\end{proof}

We next establish the general smoothness guarantee when Algorithm~\ref{alg:item-values} enters
Phase 2. Recall that~\eqref{eq:tps-deletion} allows us to delete at most $n-1$ goods when deriving
an upper bound on an agent's TPS. Our main idea is to delete at most one good from each opponent's
bundle. The difficulty is that in Phase 2, an opponent may receive one good that gives her a
positive timestamp and another that causes her to leave $I$. We show that the two priority rules
in Phase 2 allow us to control the contribution of at least one of these goods.

\begin{lemma}\label{mms:phase-two}
If Algorithm~\ref{alg:item-values} enters Phase 2 and the prediction error is at most $E<\infty$,
it achieves $\frac{1}{(3n-2)E}$-TPS.
\end{lemma}

\begin{proof}
Let $M_1$ and $M_2$ denote the sets of goods assigned in Phases 1 and 2, respectively. In
particular, the good that triggers the phase switch belongs to $M_2$. Let $K$ be the set of active
agents at the beginning of Phase 2 (Algorithm~\ref{alg:item-values}, line~\ref{ln:reset}), and let
$k=|K|$. Throughout the proof, $A_j$ denotes the final bundle of agent $j$.

Since $v_j(g)\le Ep_j(g)$ for every good $g$, applying~\eqref{eq:tps-deletion} gives
\[
\mathrm{TPS}_n(v_j)\le E\,\mathrm{TPS}_n(p_j).
\]

Thus every initially inactive agent has zero actual TPS. For every initially active agent $j$, the
normalization gives
\[
\mathrm{TPS}_n(v_j)\le E(3n-2).
\]

Consequently, receiving actual value at least $1$ suffices for the claimed guarantee.

Every good assigned in Phase 1 has prediction error at most $2$. Hence every score increment
received by an active agent $j$ in this phase satisfies
\[
\Delta_j(g)=\max\{p_j(g),v_j(g)\}\le2v_j(g).
\]

As in~\eqref{eq:increments}, summing these inequalities shows that every agent who leaves $I$ upon
reaching score $L$ in Phase 1 has received actual value at least $L/2\ge1$. Every agent who
remains active until the phase switch but does not belong to $K$ has also received actual value at
least $1$, by the definition of $U$ in Phase 1 (lines~\ref{ln:unserved}--\ref{ln:reset}). Finally,
every agent who leaves $I$ in Phase 2 has received actual value at least $1$
(lines~\ref{ln:second-exit}--\ref{ln:remove-second}).

It therefore remains to consider an agent $i\in K$ who finishes with $v_i(A_i)<1$. Since actual
values are nonnegative, $i$ belonged to $U$ throughout Phase 1 and remained active throughout
Phase 2. In particular, $I$ was never empty in Phase 2, so every good in $M_2$ was assigned to an
agent in $K$. For each $j\in K$, let $x_j=v_j(A_j\cap M_1)<1$. At the beginning of Phase 2, agent
$j$ has score $x_j$ and timestamp $0$.

\medskip\noindent
\textbf{Bounding the contribution of each opponent in Phase 2.} We first bound the actual value to
$i$ of the goods assigned to each opponent in Phase 2 after deleting at most one good.

For every $g\in M_2$, we have $v_i(g)\le\Delta_i(g)$ by the definition of the score increment in
Phase 2 (lines~\ref{ln:scored}--\ref{ln:end-wait}). Moreover, if $i$ finishes with timestamp $0$,
she still belongs to $U$ at the end of the input and hence never waited by the waiting property.
Indeed, once an agent starts waiting, she continues to wait until she leaves $U$, and no agent can
still be waiting when all goods have been assigned. In this case,
$\Delta_i(g)=\max\{p_i(g),v_i(g)\}$ for every $g\in M_2$, so $p_i(g)\le\Delta_i(g)$ also holds.

\Needspace{10\baselineskip}
\begin{claim}\label{clm:phase-two-deletion}
For every \(j\in K\setminus\{i\}\), there exists a set \(D_j\subseteq A_j\cap M_2\) with
\(|D_j|\le1\) such that
\[
v_i\bigl((A_j\cap M_2)\setminus D_j\bigr)<3-2x_j.
\]
If \(i\) finishes with timestamp \(0\), the same inequality holds with \(p_i\) in place of \(v_i\).
\end{claim}

\begin{proof}[Proof of Claim~\ref{clm:phase-two-deletion}]
Fix an agent \(j\in K\setminus\{i\}\). Among the goods that \(j\) receives in Phase 2, set aside
the following two goods whenever they exist.

\begin{itemize}
\item The good that gives \(j\) a positive timestamp.
\item The good that causes \(j\) to leave \(I\).
\end{itemize}

Each of these events occurs at most once. Indeed, an agent who receives a positive timestamp never
returns to \(U\), and an agent who leaves \(I\) never becomes active again.

We first bound the contribution of all other goods received by \(j\) in Phase 2. Consider any such
good \(h\). We must have \(\Delta_j(h)<1\). Indeed, if \(j\in U\) and \(\Delta_j(h)\ge1\), her
score reaches \(1\), so she either receives a positive timestamp or leaves \(I\)
(lines~\ref{ln:award-second}--\ref{ln:timestamp-second}). If \(j\notin U\), then
\(\Delta_j(h)=v_j(h)\) (lines~\ref{ln:scored}--\ref{ln:end-scored}), so an increment of at least
\(1\) causes her to leave \(I\).

Since the winning score increment is below \(1\), neither of the first two priority rules in Phase
2 applies. The algorithm therefore chooses an agent maximizing the score increment over \(I\)
(line~\ref{ln:max-second}). As \(i\) remains active throughout Phase 2, we have
\[
v_i(h)\le\Delta_i(h)\le\Delta_j(h).
\]
If \(i\) finishes with timestamp \(0\), we also have \(p_i(h)\le\Delta_j(h)\).

We bound the sum of these score increments separately according to whether \(j\) has already
received a positive timestamp.

\begin{itemize}
\item \textbf{Before receiving a positive timestamp.} Agent \(j\) starts Phase 2 with score
\(x_j\). After each assignment under consideration, her score remains below \(1\), since the good
that gives her a positive timestamp or causes her to leave \(I\) has been set aside. Thus the sum
of these score increments is less than \(1-x_j\).
\item \textbf{After receiving a positive timestamp.} Agent \(j\) remains outside \(U\), so every
subsequent score increment equals her actual value for the corresponding good. She has already
received actual value at least \(x_j\), and her accumulated actual value remains below \(1\) until
the assignment that causes her to leave \(I\). Since that assignment has been set aside, the sum
of these score increments is also less than \(1-x_j\).
\end{itemize}

Consequently, the goods other than those set aside have total actual value less than \(2(1-x_j)\)
to \(i\). If \(i\) finishes with timestamp \(0\), the same bound holds for their total predicted
value to \(i\).

It remains to show that deleting at most one of the goods set aside leaves a contribution of less
than \(1\). If at most one good was set aside, let \(D_j\) consist of all goods set aside.

Suppose now that both goods exist. Let \(g\) be the good that gives \(j\) a positive timestamp and
\(f\) the subsequent good that causes her to leave \(I\).

\textbf{If \(\Delta_i(f)<1\),} let \(D_j=\{g\}\). The remaining good \(f\) satisfies
\(v_i(f)\le\Delta_i(f)<1\). If \(i\) finishes with timestamp \(0\), we also have
\(p_i(f)\le\Delta_i(f)<1\).

\textbf{If \(\Delta_i(f)\ge1\),} let \(D_j=\{f\}\). We show that \(i\) finishes with a positive
timestamp and that \(v_i(g)<1\).

Consider the assignment of \(f\). Since \(j\) already had a positive timestamp, she did not belong
to \(U\). Thus she could not have been selected by the first priority rule, which chooses an agent
in \(U\) whose actual value for \(f\) is at least \(1\)
(lines~\ref{ln:priority-actual}--\ref{ln:choose-actual}).

Moreover, \(\Delta_i(f)\ge1\), so the algorithm must have selected \(j\) by minimizing the
timestamp among active agents whose score increments were at least \(1\)
(lines~\ref{ln:priority-score}--\ref{ln:min-time-second}). Since \(i\) was one of these agents, we
obtain
\[
0<t_j<t_i.
\]
The inequality is strict because at most one agent receives a positive timestamp at each step.

Recall that \(t_j\) is the arrival time of \(g\) and that a positive timestamp never changes.
Since \(t_j<t_i\) already holds immediately before the assignment of \(f\), agent \(i\) received
her positive timestamp strictly between the assignments of \(g\) and \(f\). Thus, when \(g\)
arrived, agent \(i\) was still active with timestamp \(0\) and hence belonged to \(U\).

Suppose that \(v_i(g)\ge1\). The first priority rule would then have selected an agent in \(U\)
whose actual value for \(g\) was at least \(1\). The recipient would have immediately left \(I\),
contradicting that \(g\) gave \(j\) a positive timestamp. Hence \(v_i(g)<1\).

Combining the preceding bounds gives
\[
v_i\bigl((A_j\cap M_2)\setminus D_j\bigr)
<2(1-x_j)+1=3-2x_j.
\]
If \(i\) finishes with timestamp \(0\), the case \(\Delta_i(f)\ge1\) cannot occur, so the same
bound holds for \(p_i\) with the same deletion set \(D_j\).
\end{proof}

\medskip\noindent
\textbf{Combining the two phases.} We now extend the deletion sets in
Claim~\ref{clm:phase-two-deletion} to agents outside $K$. For every $j\notin K$, let
\[
D_j=\bigl\{
g\in A_j\cap M_1:
\max\{p_i(g),v_i(g)\}\ge L
\bigr\}.
\]

\begin{claim}\label{clm:phase-one-deletion}
Every good \(g\in M_1\) with \(\max\{p_i(g),v_i(g)\}\ge L\) is assigned to an agent outside \(K\).
For every \(j\notin K\), we have \(|D_j|\le1\), and the following properties hold.

(i) If \(D_j=\{g\}\), then \(j\) belonged to \(U\) immediately before receiving \(g\) and left
\(I\) immediately afterward.

(ii) If \(j\) received a positive timestamp in Phase 1, then \(D_j=\varnothing\).
\end{claim}

\begin{proof}[Proof of Claim~\ref{clm:phase-one-deletion}]
Consider any good \(g\in M_1\) with \(\max\{p_i(g),v_i(g)\}\ge L\). Since \(i\) belonged to \(U\)
throughout Phase 1, she had timestamp \(0\) when \(g\) arrived. Moreover, \(\Delta_i(g)\ge L\), so
she could not have been removed from \(C\)
(lines~\ref{ln:wait-condition}--\ref{ln:exclude-waiting}).

The algorithm therefore selected a recipient \(j\) with timestamp \(0\) and \(\Delta_j(g)\ge L\)
(lines~\ref{ln:large-condition}--\ref{ln:min-timestamp}). Thus \(j\) belonged to \(U\) immediately
before receiving \(g\).

Since \(\Delta_j(g)\ge L\), agent \(j\) immediately left \(I\) without receiving a positive
timestamp (lines~\ref{ln:award-first}--\ref{ln:remove-first}). In particular, \(j\notin K\), and
she could not receive another such good, since the recipient of each such good must be active.
Hence \(|D_j|\le1\), and part (i) follows.

Moreover, \(j\) had timestamp \(0\) before receiving \(g\) and could not receive a positive
timestamp after leaving \(I\). Thus any agent who received a positive timestamp in Phase 1 must
have an empty deletion set, proving part (ii).
\end{proof}

Let
\[
D=\bigcup_{j\ne i}D_j.
\]

By Claims~\ref{clm:phase-two-deletion} and~\ref{clm:phase-one-deletion}, each opponent contributes
at most one good to $D$, so $|D|\le n-1$. Moreover, $D\cap A_i=\varnothing$. Since
Claim~\ref{clm:phase-one-deletion} ensures that every good $g\in M_1$ with
$\max\{p_i(g),v_i(g)\}\ge L$ is assigned to an agent outside $K$, every such good belongs to $D$.
Therefore,
\begin{equation}
\max\{p_i(g),v_i(g)\}<L
\qquad\text{for every }g\in M_1\setminus D.
\label{eq:small-goods}
\end{equation}

Claim~\ref{clm:phase-two-deletion} bounds the contribution of each opponent in Phase 2 regardless
of whether $i$ ever waited. In Phase 1, however, a waiting agent may be removed from $C$, in which
case her score increment can no longer be compared with that of the recipient. We therefore
distinguish two cases depending on whether $i$ ever waited in Phase 1.

\textbf{Case 1. Agent $i$ never waited in Phase 1.}
\nopagebreak

Since $i$ remained active throughout Phase 1 and never waited, she belonged to $C$ at every step
(lines~\ref{ln:candidates}--\ref{ln:exclude-waiting}). Thus $C$ was never empty, and every good in
Phase 1 was assigned to an active agent. Moreover, every active agent had a score below $L$
immediately before each assignment, since an agent leaves $I$ as soon as her score reaches $L$
(lines~\ref{ln:first-exit}--\ref{ln:remove-first}).

Whenever a good $g\in M_1$ was assigned to an agent $j$ with $\Delta_j(g)<L$, the algorithm
maximized the score increment over $C$ (line~\ref{ln:max-increment}), giving
\[
\max\{p_i(g),v_i(g)\}
=\Delta_i(g)\le\Delta_j(g).
\]

We now bound the actual value to $i$ of each opponent's remaining bundle.
Table~\ref{tab:phase-contributions} summarizes the contributions from the two phases.

\begin{table}[htbp]
\centering\small
\caption{Upper bounds on the actual value of each opponent's remaining bundle to agent $i$ in Case~1. If $i$ finishes with timestamp $0$, the same bounds hold for the predicted values.}\label{tab:phase-contributions}
\renewcommand{\arraystretch}{1.25}
\begin{tabular}{@{}lccc@{}}
\toprule
Opponent $j$ & \textbf{Phase 1} & \textbf{Phase 2} & \textbf{Total} \\
\midrule
$j\in K\setminus\{i\}$ & $\le2x_j$ & $<3-2x_j$ & $<3$ \\
$j\notin K,\ D_j\ne\varnothing$ & $<2$ & $0$ & $<2$ \\
$j\notin K,\ D_j=\varnothing$ & $<2L$ & $0$ & $<2L$ \\
\bottomrule
\end{tabular}
\end{table}

First, consider an agent $j\in K\setminus\{i\}$. Since $j$ remained active throughout Phase 1,
every score increment she received in that phase was below $L$. As $i$ always belonged to $C$, the
preceding comparison and~\eqref{eq:increments} give
\[
\begin{aligned}
\max\{p_i(A_j\cap M_1),v_i(A_j\cap M_1)\}
&\le\sum_{g\in A_j\cap M_1}\Delta_j(g)\\
&\le2v_j(A_j\cap M_1)=2x_j.
\end{aligned}
\]

Combining this with Claim~\ref{clm:phase-two-deletion} yields
\[
\begin{aligned}
v_i(A_j\setminus D_j)
&=v_i(A_j\cap M_1)
+v_i\bigl((A_j\cap M_2)\setminus D_j\bigr)\\
&<2x_j+(3-2x_j)=3.
\end{aligned}
\]

If $i$ finishes with timestamp $0$, Claim~\ref{clm:phase-two-deletion} also gives $p_i(A_j\setminus D_j)<3$.

Next, consider an agent $j\notin K$ with $D_j=\{g\}$. By Claim~\ref{clm:phase-one-deletion}(i),
agent $j$ belonged to $U$ immediately before receiving $g$, so her accumulated actual value was
below $1$. By~\eqref{eq:increments}, her score at that point was below $2$.

All her earlier score increments were below $L$, and each was at least both the predicted and
actual values of the corresponding good to $i$, since $i$ always belonged to $C$. Moreover, $j$
immediately left $I$ upon receiving $g$ and received no further goods in either phase. Hence
\[
\max\{p_i(A_j\setminus D_j),v_i(A_j\setminus D_j)\}
\le\sum_{f\in A_j\setminus\{g\}}\Delta_j(f)<2.
\]

Finally, consider an agent $j\notin K$ with $D_j=\varnothing$. Such an agent received no good in
Phase 2. If she received any goods in Phase 1, let $g$ be the last of them. Since $j$ was still
active immediately before receiving $g$, her score at that point was below $L$. Each earlier score
increment was at least both the predicted and actual values of the corresponding good to $i$.
Furthermore,~\eqref{eq:small-goods} gives $\max\{p_i(g),v_i(g)\}<L$. Thus
\[
\begin{aligned}
\max\{p_i(A_j),v_i(A_j)\}
&\le\sum_{f\in A_j\setminus\{g\}}\Delta_j(f)
+\max\{p_i(g),v_i(g)\}\\
&<L+L=2L.
\end{aligned}
\]

It follows from Table~\ref{tab:phase-contributions} that every opponent from whose bundle a good
was deleted contributes less than $3$, while every other opponent contributes less than $2L$,
since $3\le2L$.

There are exactly $|D|$ opponents of the first type and $n-1-|D|$ of the second type. Therefore,
\begin{equation}
\begin{aligned}
v_i\bigl(M\setminus(D\cup A_i)\bigr)
&\le3|D|+2L(n-1-|D|)\\
&=3(n-1)+(2L-3)(n-1-|D|)\\
&\le3(n-1)+(3n-2)(n-1-|D|)\\
&=(n-|D|)(3n-2)-1.
\end{aligned}
\label{eq:phase-two-bundles}
\end{equation}

The second inequality uses $2L-3\le3n-2$, which holds for every $n\ge2$. By
Claim~\ref{clm:phase-two-deletion} and the bounds on both valuations in Phase
1,~\eqref{eq:phase-two-bundles} also holds with $p_i$ in place of $v_i$ whenever $i$ finishes with
timestamp $0$.

We use~\eqref{eq:phase-two-bundles} to derive an upper bound on the actual TPS of $i$ and a lower
bound on the actual value she receives.

First, since $D\cap A_i=\varnothing$ and $v_i(A_i)<1$, we have
\[
\begin{aligned}
v_i(M\setminus D)
&=v_i(A_i)+v_i\bigl(M\setminus(D\cup A_i)\bigr)\\
&<1+(n-|D|)(3n-2)-1\\
&=(n-|D|)(3n-2).
\end{aligned}
\]

Applying~\eqref{eq:tps-deletion} gives
\[
\mathrm{TPS}_n(v_i)
\le\frac{v_i(M\setminus D)}{n-|D|}
<3n-2.
\]

We next show that $v_i(A_i)\ge1/E$.

If $i$ received a positive timestamp in Phase 2, her score reached $1$. Her score was reset to
$x_i$ at the phase switch, and every subsequent score increment satisfies
\[
\Delta_i(g)
\le\max\{p_i(g),v_i(g)\}
\le E v_i(g).
\]

Consequently,
\[
\begin{aligned}
1\le W_i
&=x_i+\sum_{g\in A_i\cap M_2}\Delta_i(g)\\
&\le x_i+E v_i(A_i\cap M_2)\\
&\le E v_i(A_i).
\end{aligned}
\]

The last inequality follows from $E\ge1$ and $x_i=v_i(A_i\cap M_1)$.

Otherwise, $i$ finishes with timestamp $0$. Applying~\eqref{eq:phase-two-bundles} to $p_i$ and
using~\eqref{eq:tps-deletion} together with the normalization $\mathrm{TPS}_n(p_i)=3n-2$, we
obtain
\[
\begin{aligned}
p_i(A_i)
&=p_i(M\setminus D)-p_i\bigl(M\setminus(D\cup A_i)\bigr)\\
&\ge(n-|D|)(3n-2)-\bigl((n-|D|)(3n-2)-1\bigr)\\
&=1.
\end{aligned}
\]

Hence $v_i(A_i)\ge p_i(A_i)/E\ge1/E$.

In either case,
\[
v_i(A_i)
\ge\frac1E
\ge\frac{\mathrm{TPS}_n(v_i)}{(3n-2)E},
\]
as required.

\textbf{Case 2. Agent $i$ waited in Phase 1.}
\nopagebreak

Since $i$ belonged to $U$ throughout Phase 1, the waiting property implies that she was still
waiting at the phase switch. At that point, $U=K$, so $r_i\ge k$. Thus at least $k$ goods in $M_2$
have predicted value at least $L$ to $i$.

Moreover, when $i$ started waiting, some agent $h$ already had a positive timestamp. By
lines~\ref{ln:timestamp-condition}--\ref{ln:timestamp-first}, agent $h$ had accumulated actual
value at least $1$ and therefore does not belong to $K$. By
Claim~\ref{clm:phase-one-deletion}(ii), $D_h=\varnothing$.

Since at least one opponent has an empty deletion set and every other opponent contributes at most
one good to $D$, we have
\[
|D|\le n-2,\qquad n-|D|\ge2.
\]

We first establish a lower bound on the actual value received by $i$. By the waiting property, $i$
must leave $U$ by the end of the input. Since she remains active throughout Phase 2, she must
receive a positive timestamp in this phase.

Until receiving this timestamp, $i$ continues to wait. Hence, by
lines~\ref{ln:unscored}--\ref{ln:end-wait} of Algorithm~\ref{alg:item-values}, her score increment
for each good $g$ satisfies
\[
\Delta_i(g)=
\begin{cases}
v_i(g),&p_i(g)<L,\\[3pt]
\max\{p_i(g),v_i(g)\},&p_i(g)\ge L.
\end{cases}
\]

At the phase switch, her score equals her accumulated actual value. When she receives her positive
timestamp, her score reaches $1$ while her accumulated actual value remains below $1$. Thus she
must have received some good $g$ in Phase 2 with $\Delta_i(g)>v_i(g)$. Since she was waiting
immediately before receiving this good, we must have $p_i(g)\ge L$. It follows that
\[
v_i(A_i)\ge v_i(g)\ge\frac{p_i(g)}E\ge\frac LE.
\]

It remains to bound her actual TPS. Every good in $M_2$ was assigned to an agent in $K$. By
Claim~\ref{clm:phase-two-deletion} and $v_i(A_i)<1$,
\[
\begin{aligned}
v_i(M_2\setminus D)
&=v_i(A_i\cap M_2)
+\sum_{j\in K\setminus\{i\}}
v_i\bigl((A_j\cap M_2)\setminus D_j\bigr)\\
&\le v_i(A_i)
+\sum_{j\in K\setminus\{i\}}(3-2x_j)\\
&<1+3(k-1)=3k-2.
\end{aligned}
\]

To bound the contribution from Phase 1, observe that every good $g\in M_1\setminus D$ satisfies
$p_i(g)<L$ by~\eqref{eq:small-goods}, while at least $k$ goods in $M_2$ have predicted value at
least $L$. Since $L\le3n-2$, we obtain
\[
\begin{aligned}
p_i(M_1\setminus D)+kL
&\le\sum_{g\in M_1\setminus D}
       \min\{p_i(g),3n-2\}
+\sum_{g\in M_2}
       \min\{p_i(g),3n-2\}\\
&\le\sum_{g\in M}\min\{p_i(g),3n-2\}\\
&=n(3n-2).
\end{aligned}
\]

The last equality follows from the definition of TPS and the normalization $\mathrm{TPS}_n(p_i)=3n-2$.

Every good assigned in Phase 1 has prediction error at most $2$, so $v_i(M_1\setminus
D)\le2p_i(M_1\setminus D)$. Combining the two phases and using $3k-2\le2kL$, we obtain
\[
\begin{aligned}
v_i(M\setminus D)
&=v_i(M_1\setminus D)+v_i(M_2\setminus D)\\
&<2p_i(M_1\setminus D)+3k-2\\
&\le2\bigl(p_i(M_1\setminus D)+kL\bigr)\\
&\le2n(3n-2).
\end{aligned}
\]

Since $n-|D|\ge2$, applying~\eqref{eq:tps-deletion} gives
\[
\begin{aligned}
\mathrm{TPS}_n(v_i)
&\le\frac{v_i(M\setminus D)}{n-|D|}\\
&<\frac{2n(3n-2)}2\\
&=n(3n-2)\\
&\le L(3n-2).
\end{aligned}
\]

Together with $v_i(A_i)\ge L/E$, this yields
\[
v_i(A_i)
\ge\frac LE
\ge\frac{\mathrm{TPS}_n(v_i)}{(3n-2)E}.
\]

This completes the proof of both cases.
\end{proof}

\begin{proof}[Proof of Theorem~\ref{mms:adaptive}]
If Algorithm~\ref{alg:item-values} enters Phase 2, Lemma~\ref{mms:phase-two} gives the desired
smoothness guarantee. Otherwise, the prediction error is at most $\min\{E,2\}$. By
Lemma~\ref{mms:phase-one}, the algorithm achieves an approximation factor of
\[
\frac{L}{(3n-2)\min\{E,2\}^2}
\ge \frac{1}{(3n-2)E},
\]
where the inequality follows from $\min\{E,2\}^2\le 2E\le LE$. The stronger guarantee for $1\le
E\le2$ follows directly from Lemma~\ref{mms:phase-one}. Scaling the valuations back preserves all
approximation factors.

Taking $E=1$ gives a consistency guarantee of
\[
\frac{L}{3n-2}\ge\frac{n}{3n-2}>\frac13.
\]

For $n=2$, we have $L=8/3$, so the consistency guarantee improves to $2/3$. To see that this is
optimal, consider an instance with accurate predictions in which both agents value each of three
goods at $1$. Each agent's TPS is $3/2$, and every allocation gives some agent at most one good.
Hence no algorithm can achieve consistency greater than $2/3$ for TPS, even offline.
\end{proof}

Theorem~\ref{mms:adaptive} immediately yields the same approximation guarantees for MMS. For two
agents, it also implies approximation guarantees for EF1.

\begin{samepage}
\begin{corollary}\label{envy:ef1-cor}
Algorithm~\ref{alg:item-values} achieves the same approximation factors for MMS as those in
Theorem~\ref{mms:adaptive}. For two agents, it additionally achieves the following guarantees for
EF1.

\begin{enumerate}
\item \textbf{Consistency.} With accurate predictions, the algorithm achieves $\frac12$-EF1.
\item \textbf{Smoothness.} For every $E\ge1$, the algorithm achieves $\frac{1}{8E-1}$-EF1 on
inputs of prediction error at most $E$. For $1\le E\le2$, the guarantee improves to
$\frac{1}{3E^2-1}$-EF1.
\end{enumerate}
\end{corollary}
\end{samepage}

\begin{proof}
The MMS guarantees follow immediately from Theorem~\ref{mms:adaptive} and the implication from TPS
to MMS in Section~\ref{sec:model}. For two agents, the pairwise maximin share coincides with the
maximin share. Thus, by Amanatidis et al.~\cite[Proposition~4.6]{abm}, every $\beta$-MMS allocation is also
$\frac{\beta}{2-\beta}$-EF1 for $0<\beta<1$. Substituting $\beta=2/3$, $1/(4E)$, and $2/(3E^2)$
gives the three claimed EF1 guarantees.
\end{proof}

\subsection{Upper bounds}\label{sec:item-bounds}

We use a single construction to establish upper bounds on both smoothness and robustness for
TPS, MMS, and EF1. The smoothness bound matches the guarantees of Section~\ref{sec:item-algorithm}
for TPS and MMS, and for EF1 when $n=2$. We then investigate whether the inverse-linear
dependence on $E$ for TPS and MMS extends to frequency predictions.

\begin{samepage}
\begin{theorem}\label{mms:inverse}
Fix $n\ge2$. For MMS, TPS, and EF1, the following upper bounds hold for deterministic online
algorithms with item-value predictions.

\begin{enumerate}
\item \textbf{Smoothness.} For every algorithm $\mathcal A$ that does not know the prediction
error bound, the worst-case approximation factor on inputs of prediction error at most $E$ is
$O_{\mathcal A,n}(1/E)$.
\item \textbf{Robustness.} For every fixed $m>n$, no algorithm can guarantee a positive
approximation factor depending only on $n$ and $m$, even if the prediction error bound $E$ is
known in advance.
\end{enumerate}
\end{theorem}
\end{samepage}

\begin{proof}
We use the same observation as in the proof of Proposition~\ref{base:transfer}. Suppose that an
agent $i$ receives value at most $x$ and that $n$ goods assigned to other agents are each worth at
least $y>0$ to her. Then her approximation factors for MMS, TPS, and EF1 are all at most $x/y$.
Indeed, placing these $n$ goods in distinct bundles shows that her MMS, and hence her TPS, is at
least $y$. Moreover, some other agent receives at least two of these goods, so removing any one
good from that agent's bundle leaves value at least $y$ to $i$.

For any $m>n$ and $1\le z\le E$, every agent predicts value $1$ for each of the first $n+1$ goods.
The remaining $m-n-1$ goods have predicted and actual value zero. The first $n-2$ goods are each
worth $z$ to every agent, and good $n-1$ is worth $1$ to every agent. Choose an agent $j$ who has
received no good so far. Good $n$ is worth $1/z$ to $j$ and $z$ to every other agent. We determine
the actual value of good $n+1$ according to the allocation of the first $n$ goods.

\textbf{Case 1. Some agent has received no good after the first $n$ assignments.} Let good $n+1$
be worth $1/E$ to every agent. An agent who has received none of the first $n$ goods receives
total value at most $1/E$. Since each of the first $n$ goods is worth at least $1/z$ to her, the
preceding observation bounds all three approximation factors by $z/E$.

\textbf{Case 2. Every agent has received a good after the first $n$ assignments.} Let good $n+1$
be worth $E$ to every agent. Since the first $n$ goods were assigned to distinct agents, agent $j$
received good $n$. Let $i$ be the recipient of good $n-1$.

If $j$ does not receive good $n+1$, her total value is $1/z$, while she values each of the first
$n-1$ goods and good $n+1$ at least $1$. If $j$ receives good $n+1$, agent $i$ receives total
value $1$, while she values each of the first $n-2$ goods and the last two positive goods at least
$z$. In either case, all three approximation factors are at most $1/z$.

Both constructions have prediction error exactly $E$.

\textbf{Smoothness.} Fix a deterministic online algorithm $\mathcal A$ that does not know $E$. For
any fixed $m$ and $z$, the predictions and the actual values of the first $n$ goods are
independent of $E$. Consequently, the allocation of these goods is the same for every $E\ge z$.

If Case 1 occurs for some $m_0>n$ and $z_0\ge1$, fix such a pair. For every $E\ge z_0$, the
construction gives an approximation factor of at most $z_0/E$. Otherwise, Case 2 occurs for every
$m>n$ and $z\ge1$. Taking $z=E$ gives an approximation factor of at most $1/E$. In either case,
the worst-case approximation factor is $O_{\mathcal A,n}(1/E)$.

\textbf{Robustness.} For any fixed $m>n$, take $z=\sqrt E$. Both cases give the same upper bound
$z/E=1/z=1/\sqrt E$, even if the algorithm knows $E$ in advance. Letting $E$ tend to infinity
rules out any positive approximation guarantee depending only on $n$ and $m$.
\end{proof}

\medskip\noindent
\textbf{Frequency predictions.} Before the first arrival, each agent provides only a multiset of
$m$ predicted values. We distinguish two cases according to whether the algorithm learns which
prediction corresponds to each good when it arrives.

Suppose first that when good $g$ arrives, the algorithm observes both $p_i(g)$ and $v_i(g)$ for
every agent $i$. Algorithm~\ref{alg:item-values} uses the predictions in advance only to compute
each agent's predicted TPS and count her large goods after normalization. Both quantities can be
computed from her multiset. The algorithm therefore makes exactly the same assignments as with
item-value predictions. All guarantees in Section~\ref{sec:item-algorithm} hold when prediction
error is measured on the revealed pairs $(p_i(g),v_i(g))$.

Can we retain the inverse-linear dependence on $E$ if only the actual values are revealed upon
arrival? Let $p_{i,(r)}$ and $v_{i,(r)}$ denote the $r$th smallest predicted and actual values
of agent $i$, respectively. In this case, we define the prediction error ex post as
\[
\max_{i\in N,\,1\le r\le m}
\operatorname{err}\bigl(p_{i,(r)},v_{i,(r)}\bigr).
\]

Since the rank of an arriving good may depend on the values of future goods, the algorithm cannot
in general determine the corresponding prediction upon arrival. With accurate frequency
predictions, every feasible offline share can be attained online~\cite{npt}.

\begin{proposition}\label{mms:frequency}
Suppose that agents provide frequency predictions and that only actual values are revealed upon
arrival. For every deterministic online algorithm that does not know the error bound, the
worst-case approximation factor on inputs of prediction error at most $E$ is $o(1/E)$ for both
MMS and TPS. Moreover, for arbitrarily large $E$, this factor is at most $2/E^{\sqrt2}$.
\end{proposition}

\begin{proof}
Fix a deterministic online algorithm $\mathcal A$ and let $R_{\mathcal A}(E)$ denote its
worst-case MMS approximation factor on inputs of prediction error at most $E$. We show that for
every $K>1$ and $1\le u\le K$, at least one of the following inequalities holds.
\begin{equation}
R_{\mathcal A}(K)\le\frac{2}{Ku}
\qquad\text{or}\qquad
R_{\mathcal A}(u)\le\frac{2u}{K}.
\label{eq:frequency}
\end{equation}

Consider an instance with $m=n+2$ goods. Every agent provides the same multiset of predicted
values, consisting of $n-2$ copies of $K^3u$ and the four values $K,K,K^2u,K^3$. The first $n-2$
goods are each worth $K^3u$ to every agent, and good $n-1$ is worth $Ku$ to every agent. Let $i$
be the recipient of good $n-1$, and choose an agent $j$ who has received no good so far. For the
remaining goods, we specify the actual values of agents $i$ and $j$ as an ordered pair, with every
other agent having the same values as $i$. Good $n$ has values $(K^3u,K^2)$.

In computing the prediction error below, we omit the $n-2$ largest entries from both sorted
vectors, since they are all equal to $K^3u$. The remaining sorted predicted values are
$(K,K,K^2u,K^3)$.

\textbf{Case 1. Some agent has received no good after the first $n$ assignments.} Let goods $n+1$
and $n+2$ both be worth $1$ to every agent. An agent who has received none of the first $n$ goods
receives total value at most $2$. Since each of the first $n$ goods is worth at least $Ku$ to her,
her MMS is at least $Ku$. Hence her approximation factor is at most $2/(Ku)$.

The remaining sorted actual values of each agent are either $(1,1,Ku,K^3u)$ or $(1,1,Ku,K^2)$. The
corresponding ratios of actual to predicted values are
\[
(1/K,1/K,1/K,u)
\qquad\text{or}\qquad
(1/K,1/K,1/K,1/K).
\]

Since $1\le u\le K$, the prediction error is $K$.

\textbf{Case 2. Every agent has received a good after the first $n$ assignments.} Since the first
$n$ goods were assigned to distinct agents, agents $i$ and $j$ have received values $Ku$ and
$K^2$, respectively. Let good $n+1$ have values $(K^2,K^3u)$.

If $i$ does not receive good $n+1$, let good $n+2$ be worth $Ku$ to every agent. Agent $i$
receives total value at most $2Ku$. She values each of the first $n-2$ goods and goods $n$ and
$n+1$ at least $K^2$. Thus her MMS is at least $K^2$, and her approximation factor is at most
$2Ku/K^2=2u/K$. The remaining sorted actual values of every agent are $(Ku,Ku,K^2,K^3u)$. The
corresponding ratios of actual to predicted values are $(u,u,1/u,u)$, so the prediction error is
$u$.

If $i$ receives good $n+1$, let good $n+2$ be worth $K^3u$ to every agent. At least one of $i$ and
$j$ does not receive good $n+2$ and hence receives total value at most $Ku+K^2\le2K^2$. Both
agents value the first $n-2$ goods, one of goods $n$ and $n+1$, and good $n+2$ at $K^3u$ each.
Thus both have MMS at least $K^3u$, and the approximation factor of the agent who misses good
$n+2$ is at most $2K^2/(K^3u)=2/(Ku)$. The remaining sorted actual values of every agent are
$(Ku,K^2,K^3u,K^3u)$. The corresponding ratios of actual to predicted values are $(u,K,K,u)$, so
the prediction error is $K$.

All constructions have identical frequency predictions, and the adversary determines each
subsequent good using only previous assignments. Since $\mathcal A$ does not know the prediction
error bound, the preceding cases establish~\eqref{eq:frequency}.

\textbf{Deriving the bounds.} Since $R_{\mathcal A}(E)$ is nonincreasing in $E$, both conclusions
follow immediately if $R_{\mathcal A}(u)=0$ for some finite $u$. Otherwise, fix any $u\ge1$. For
all sufficiently large $K$, we have $2u/K<R_{\mathcal A}(u)$. Hence~\eqref{eq:frequency} implies
$KR_{\mathcal A}(K)\le2/u$, and therefore
\[
\limsup_{K\to\infty}KR_{\mathcal A}(K)
\le\frac2u.
\]

Letting $u\to\infty$ gives $R_{\mathcal A}(E)=o(1/E)$.

Finally, take $u=K^{\sqrt2-1}$. Since $Ku=K^{\sqrt2}$ and $K/u=u^{\sqrt2}$,~\eqref{eq:frequency} gives
\[
R_{\mathcal A}(K)\le\frac{2}{K^{\sqrt2}}
\qquad\text{or}\qquad
R_{\mathcal A}(u)\le\frac{2}{u^{\sqrt2}}.
\]

Both $K$ and $u$ tend to infinity as $K\to\infty$. Thus $R_{\mathcal A}(E)\le2/E^{\sqrt2}$ for
arbitrarily large $E$. Both upper bounds extend to TPS by the implication from TPS to MMS in
Section~\ref{sec:model}.
\end{proof}

\subsection{A quadratic loss for EFX}\label{sec:envy}

We return to item-value predictions. For two agents, Corollary~\ref{envy:ef1-cor} and
Theorem~\ref{mms:inverse} establish optimal smoothness of $\Theta(1/E)$ for EF1. In an EF1
comparison, an agent can remove her most valuable good from another agent's bundle. EFX also
requires the comparison to hold after removing a less valuable good of positive value, leaving the
most valuable good in the bundle. We exploit this distinction to show that the quadratic
dependence on $E$ in Proposition~\ref{base:transfer} is unavoidable for EFX.

\begin{theorem}\label{envy:efx}
For every $E\ge1$, no deterministic online algorithm with item-value predictions can guarantee an
EFX approximation factor greater than $1/E^2$ on all inputs of prediction error $E$. This upper
bound holds even if the algorithm knows $E$ and the arrival order in advance, all agents have
identical predictions, and all predicted and actual values are strictly positive.
\end{theorem}

\begin{proof}
Fix $E\ge1$ and a deterministic online algorithm. For an integer $k\ge1$, consider an instance
consisting of $(n-1)(k+1)$ goods followed by a final good $f$. Every agent predicts value $1/k$
for each of the first $(n-1)(k+1)$ goods and value $1$ for $f$.

Upon the arrival of each good $g\ne f$, let its actual value to agent $i$ be
\[
v_i(g)=
\begin{cases}
E/k,&\text{if }A_i=\varnothing,\\[4pt]
1/(kE),&\text{otherwise},
\end{cases}
\]
where $A_i$ denotes her bundle immediately before the assignment of $g$. Thus, among the goods
preceding $f$, each agent values the first good she receives at $E/k$ and each subsequent good she
receives at $1/(kE)$.

\textbf{Case 1. Some agent has received no good when $f$ arrives.} Let $f$ be worth $1/E$ to every
agent. Choose an agent $i$ who has received no earlier good. Her final bundle has value at most
$1/E$. Since the first $(n-1)(k+1)$ goods were assigned to at most $n-1$ agents, some agent $j$
received at least $k+1$ of them. Agent $i$ values each of these goods at $E/k$, since her bundle
remained empty throughout their arrival. Removing any one of them from $A_j$ leaves at least $k$
such goods. Hence, for any such good $g$,
\[
\frac{v_i(A_i)}{v_i(A_j\setminus\{g\})}
\le\frac{1/E}{k\cdot E/k}
=\frac1{E^2}.
\]

\textbf{Case 2. Every agent has received a good when $f$ arrives.} Let $f$ be worth $E$ to every
agent, and let $j$ be its recipient. Among the $n-1$ agents other than $j$, some agent $i$
received at most $k+1$ of the first $(n-1)(k+1)$ goods. She values the first of these goods at
$E/k$ and each of the others at $1/(kE)$. Hence,
\[
v_i(A_i)
\le\frac Ek+k\cdot\frac1{kE}
=\frac Ek+\frac1E.
\]

Agent $j$ received at least one good $g$ before $f$ arrived. Since $v_i(g)>0$, the EFX requirement
applies to the removal of $g$ from $A_j$. The remaining bundle still contains $f$, so
\[
\frac{v_i(A_i)}{v_i(A_j\setminus\{g\})}
\le\frac{E/k+1/E}{E}
=\frac1k+\frac1{E^2}.
\]

In both cases, every actual value is either $E$ or $1/E$ times its prediction, and the EFX
approximation factor is at most $1/k+1/E^2$. Since $k$ can be arbitrarily large for fixed $n$ and
$E$, no deterministic online algorithm can guarantee an approximation factor greater than $1/E^2$.
\end{proof}

Under nonnegative additive valuations, a complete EFX allocation always exists for
$n\le3$~\cite{chaudhury24}, and a complete $1/\sqrt2$-EFX allocation always exists for arbitrary
$n$~\cite{afshinmehr26}. Combining these results with Proposition~\ref{base:transfer} gives
deterministic online algorithms achieving $1/E^2$-EFX for $n\le3$ and $1/(\sqrt2 E^2)$-EFX for
arbitrary $n$, without knowing the prediction error bound. Together with Theorem~\ref{envy:efx},
this establishes optimal smoothness of $\Theta(1/E^2)$ for EFX, with the exact optimal factor
$1/E^2$ for $n\le3$.

\section{Conclusion}\label{sec:conclusion}

For PROP1 with total-value predictions, we established a separation between exact and approximate
consistency. For fixed $n$, any fixed consistency requirement $0<c<1$ allows an algorithm to
simultaneously achieve optimal smoothness $\Theta(1/\ln\ln E)$ and robustness $\Theta(1/\ln m)$.
Requiring exact consistency rules out both rates.

With item-value predictions, our results reveal different levels of sensitivity to prediction
error across fairness notions. For fixed $n$, PROP1 admits $\Omega(1/\ln\ln E)$-smoothness by
simply aggregating the item-value predictions into total-value predictions. For TPS and MMS, the
optimal smoothness is $\Theta(1/E)$, improving upon the quadratic dependence incurred by fixing
the allocation in advance. The distinction between EF1 and EFX is particularly clear. For two
agents, the optimal smoothness drops from $\Theta(1/E)$ for EF1 to $\Theta(1/E^2)$ for EFX. The
latter bound holds for every $n$.

Several questions remain open. What are the optimal smoothness and robustness guarantees for PROP1
under exact consistency with total-value predictions? Can item-value predictions improve upon the
double-logarithmic dependence on $E$ achievable with total-value predictions? Finally, for EF1
with three or more agents, can an online algorithm close the gap between the $\Omega(1/E^2)$
guarantee and the $O(1/E)$ upper bound for fixed $n$?


\begin{thebibliography}{99}
\addcontentsline{toc}{section}{\refname}
\raggedright

\bibitem{afshinmehr26}
Afshinmehr, M., Amanatidis, G., Ashuri, A., Vishwa Prakash HV, Santorinaios, C., and Teh, N.
\href{https://arxiv.org/abs/2611.41829v2}{$1/\sqrt{2}$-EFX Allocations Exist}. arXiv:2611.41829v2, 2026.

\bibitem{aleksandrov15}
Aleksandrov, M., Aziz, H., Gaspers, S., and Walsh, T.
\href{https://ijcai.org/proceedings/2015/360}{Online Fair Division: Analysing a Food Bank Problem}. In \emph{Proceedings of the 24th International Joint Conference on Artificial Intelligence} (IJCAI), pp.~2540--2545, 2015.

\bibitem{abm}
Amanatidis, G., Birmpas, G., and Markakis, E.
\href{https://doi.org/10.24963/ijcai.2018/6}{Comparing Approximate Relaxations of Envy-Freeness}. In \emph{Proceedings of the 27th International Joint Conference on Artificial Intelligence} (IJCAI), pp.~42--48, 2018.

\bibitem{antoniadis23}
Antoniadis, A., Boyar, J., Eliáš, M., Favrholdt, L. M., Hoeksma, R., Larsen, K. S., Polak, A., and Simon, B.
\href{https://proceedings.mlr.press/v202/antoniadis23a.html}{Paging with Succinct Predictions}. In \emph{Proceedings of the 40th International Conference on Machine Learning} (ICML), PMLR 202, pp.~952--968, 2023.

\bibitem{feige}
Babaioff, M., Ezra, T., and Feige, U.
\href{https://doi.org/10.1007/978-3-031-22832-2_14}{On Best-of-Both-Worlds Fair-Share Allocations}. In \emph{Proceedings of the 18th International Conference on Web and Internet Economics} (WINE), LNCS 13778, pp.~237--255, 2022.

\bibitem{bamas20}
Bamas, E., Maggiori, A., Rohwedder, L., and Svensson, O.
\href{https://proceedings.neurips.cc/paper_files/paper/2020/hash/af94ed0d6f5acc95f97170e3685f16c0-Abstract.html}{Learning Augmented Energy Minimization via Speed Scaling}. In \emph{Advances in Neural Information Processing Systems} (NeurIPS), 33, pp.~15350--15359, 2020.

\bibitem{banerjee22}
Banerjee, S., Gkatzelis, V., Gorokh, A., and Jin, B.
\href{https://doi.org/10.1137/1.9781611977073.1}{Online Nash Social Welfare Maximization with Predictions}. In \emph{Proceedings of the 2022 Annual ACM-SIAM Symposium on Discrete Algorithms} (SODA), pp.~1--19, 2022.

\bibitem{banerjee23}
Banerjee, S., Gkatzelis, V., Hossain, S., Jin, B., Micha, E., and Shah, N.
\href{https://ijcai.org/proceedings/2023/3}{Proportionally Fair Online Allocation of Public Goods with Predictions}. In \emph{Proceedings of the 32nd International Joint Conference on Artificial Intelligence} (IJCAI), pp.~20--28, 2023.

\bibitem{benomarPerchet25}
Benomar, Z., and Perchet, V.
\href{https://proceedings.mlr.press/v258/benomar25a.html}{On Tradeoffs in Learning-Augmented Algorithms}. In \emph{Proceedings of the 28th International Conference on Artificial Intelligence and Statistics} (AISTATS), PMLR 258, pp.~802--810, 2025.

\bibitem{benomarEtAl25}
Benomar, Z., Croissant, L., Perchet, V., and Angelopoulos, S.
\href{https://proceedings.mlr.press/v267/benomar25a.html}{Pareto-Optimality, Smoothness, and Stochasticity in Learning-Augmented One-Max-Search}. In \emph{Proceedings of the 42nd International Conference on Machine Learning} (ICML), PMLR 267, pp.~3776--3805, 2025.

\bibitem{bef}
Berlin, A., Eden, A., and Feldman, Y.
\href{https://arxiv.org/abs/2611.40073}{Online Maximin-Share Allocation with MMS Advice}. arXiv:2611.40073, 2026.

\bibitem{bramsTaylor96}
Brams, S. J., and Taylor, A. D.
\href{https://doi.org/10.1017/CBO9780511598975}{\emph{Fair Division: From Cake-Cutting to Dispute Resolution}}. Cambridge University Press, 1996.

\bibitem{budish11}
Budish, E.
\href{https://doi.org/10.1086/664613}{The Combinatorial Assignment Problem: Approximate Competitive Equilibrium from Equal Incomes}. \emph{Journal of Political Economy}, 119(6), pp.~1061--1103, 2011.

\bibitem{chaudhury24}
Chaudhury, B. R., Garg, J., and Mehlhorn, K.
\href{https://doi.org/10.1145/3616009}{EFX Exists for Three Agents}. \emph{Journal of the ACM}, 71(1), 2024.

\bibitem{chenLong26}
Chen, T., and Long, J.
\href{https://arxiv.org/abs/2609.23577v2}{Randomized Online Fair Division: High-Probability and Expected Realized Fairness}. arXiv:2609.23577v2, 2026.

\bibitem{chenTan26}
Chen, T., and Tan, Z.
\href{https://arxiv.org/abs/2606.15404}{Competitive Analysis for Online Fair Division under Multiple Fairness Notions}. arXiv:2606.15404, 2026.

\bibitem{cz}
Chen, T., and Zhu, H.
\href{https://arxiv.org/abs/2612.05266}{Online Fair Division with Maximin Share Information}. arXiv:2612.05266, 2026.

\bibitem{choo}
Choo, D., Fu, W., Neoh, T. Y., Poon, T.-Y., and Teh, N.
\href{https://proceedings.mlr.press/v306/choo26a.html}{Approximate Proportionality in Online Fair Division}. In \emph{Proceedings of the 43rd International Conference on Machine Learning} (ICML), PMLR 306, pp.~20417--20450, 2026.

\bibitem{cohen24}
Cohen, I. R., Eden, A., Eden, T., and Vasilyan, A.
\href{https://proceedings.neurips.cc/paper_files/paper/2024/hash/c6e03e056d9ae8e852ec3100dbe75357-Abstract-Conference.html}{Plant-and-Steal: Truthful Fair Allocations via Predictions}. In \emph{Advances in Neural Information Processing Systems} (NeurIPS), 37, pp.~110057--110096, 2024.

\bibitem{cohen26}
Cohen, S., Teh, N., and Wooldridge, M.
\href{https://arxiv.org/abs/2609.28333}{Online Fair Division under an Oblivious Adversary}. arXiv:2609.28333, 2026.

\bibitem{dusun}
Du, Y., and Sun, A.
\href{https://arxiv.org/abs/2609.13650}{Online Fair Division: Pushing the Frontier of Approximate Proportionality}. arXiv:2609.13650, 2026.

\bibitem{elenter24}
Elenter, A., Angelopoulos, S., Dürr, C., and Lefki, Y.
\href{https://proceedings.neurips.cc/paper_files/paper/2024/hash/11c6625b0481a7d5625831369f6b7c82-Abstract-Conference.html}{Overcoming Brittleness in Pareto-Optimal Learning Augmented Algorithms}. In \emph{Advances in Neural Information Processing Systems} (NeurIPS), 37, pp.~9329--9357, 2024.

\bibitem{kms}
Kulkarni, P., Mehta, R., and Shahkar, P.
\href{https://doi.org/10.1145/3736252.3742604}{Online Fair Division: Towards Ex-Post Constant MMS Guarantees}. In \emph{Proceedings of the 26th ACM Conference on Economics and Computation} (EC), p.~638, 2025.
Full version available at \href{https://arxiv.org/abs/2503.02088}{arXiv:2503.02088}.

\bibitem{lykouris18}
Lykouris, T., and Vassilvitskii, S.
\href{https://proceedings.mlr.press/v80/lykouris18a.html}{Competitive Caching with Machine Learned Advice}. In \emph{Proceedings of the 35th International Conference on Machine Learning} (ICML), PMLR 80, pp.~3296--3305, 2018.

\bibitem{mp}
Melissourgos, T., and Protopapas, N.
\href{https://arxiv.org/abs/2508.04779}{Online EFX Allocations with Predictions}. Extended abstract in \emph{Proceedings of the 25th International Conference on Autonomous Agents and Multiagent Systems} (AAMAS), pp.~3519--3521, 2026.

\bibitem{moulin03}
Moulin, H.
\href{https://mitpress.mit.edu/9780262134231/fair-division-and-collective-welfare/}{\emph{Fair Division and Collective Welfare}}. MIT Press, 2003.

\bibitem{ntg}
Neoh, T. Y., and Teh, N.
\href{https://arxiv.org/abs/2609.05310}{Closing Gaps in Online Fair Division}. arXiv:2609.05310, 2026a.

\bibitem{ntf}
Neoh, T. Y., and Teh, N.
\href{https://arxiv.org/abs/2610.34625}{Online Fair Division with Frequency Predictions}. arXiv:2610.34625, 2026b.

\bibitem{npt}
Neoh, T. Y., Peters, J., and Teh, N.
\href{https://proceedings.mlr.press/v306/neoh26a.html}{Online Fair Division with Additional Information}. In \emph{Proceedings of the 43rd International Conference on Machine Learning} (ICML), PMLR 306, pp.~92207--92241, 2026.

\bibitem{procaccia24}
Procaccia, A. D., Schiffer, B., and Zhang, S.
\href{https://proceedings.neurips.cc/paper_files/paper/2024/hash/17bae482066287ce54814514cf12f248-Abstract-Conference.html}{Honor Among Bandits: No-Regret Learning for Online Fair Division}. In \emph{Advances in Neural Information Processing Systems} (NeurIPS), 37, pp.~13183--13227, 2024.

\bibitem{purohit18}
Purohit, M., Svitkina, Z., and Kumar, R.
\href{https://proceedings.neurips.cc/paper_files/paper/2018/hash/73a427badebe0e32caa2e1fc7530b7f3-Abstract.html}{Improving Online Algorithms via ML Predictions}. In \emph{Advances in Neural Information Processing Systems} (NeurIPS), 31, pp.~9661--9670, 2018.

\bibitem{steinhaus48}
Steinhaus, H.
The Problem of Fair Division. \emph{Econometrica}, 16(1), pp.~101--104, 1948.

\bibitem{weiZhang20}
Wei, A., and Zhang, F.
\href{https://proceedings.neurips.cc/paper_files/paper/2020/hash/5bd844f11fa520d54fa5edec06ea2507-Abstract.html}{Optimal Robustness-Consistency Trade-offs for Learning-Augmented Online Algorithms}. In \emph{Advances in Neural Information Processing Systems} (NeurIPS), 33, pp.~8042--8053, 2020.

\bibitem{zbw}
Zhou, S., Bai, R., and Wu, X.
\href{https://proceedings.mlr.press/v202/zhou23a.html}{Multi-agent Online Scheduling: MMS Allocations for Indivisible Items}. In \emph{Proceedings of the 40th International Conference on Machine Learning} (ICML), PMLR 202, pp.~42506--42516, 2023.

\end{thebibliography}
\end{document}